\documentclass[preprint,12pt]{elsarticle}

\usepackage{amsmath,amssymb}
\usepackage{graphicx}
\usepackage{booktabs}
\usepackage{xcolor}
\usepackage{url}
\usepackage{subcaption}
\usepackage{multirow}
\usepackage{siunitx}
\usepackage{multirow}
\usepackage{tabularx}
\usepackage{float}

\journal{Physics of Fluids}

\begin{document}

\begin{frontmatter}

\title{A Unified Comparison of Full-Order CFD, Reduced Order Models,
and Physics-Informed Neural Networks for Cylinder-Wake Dynamics}

\author[imt]{Hassaan Idrees\corref{cor}}
\ead{hassaan.idrees@imtlucca.it}

\author[imt]{Mazhar Shehzad}

\author[sa]{Nemo Malhomme}

\author[ucd]{Muhammad Sajid}

\author[imt]{Andrea Mola}

\author[imt]{Marco Paggi}

\cortext[cor]{Corresponding author.}

\address[imt]{Multi-scale Analysis of Materials (MUSAM), 
IMT School for Advanced Studies Lucca, Lucca, Italy}

\address[sa]{The BioRobotics Institute, 
Sant'Anna School of Advanced Studies, Pisa, Italy}

\address[ucd]{School of Mechanical and Material Engineering, University College Dublin, Dublin, Ireland}

\begin{abstract}
Predicting vortex shedding from bluff bodies across different operating conditions remains computationally expensive. Reduced Order Models (ROMs) and Physics-Informed Neural Networks (PINNs) offer faster alternatives, but their parametric accuracy and extrapolation behaviour are rarely assessed under identical conditions. Here we compare a Full Order Model (FOM), a ROM and a hybrid PINN in two-dimensional simulations of flow past a circular cylinder. Both surrogate models were trained at six Reynolds numbers, $\mathit{Re} = 200$--$250$, and tested at multiple unseen Reynold numbers both inside and outside this training range. The results indicate that inside the training interval, both models achieve comparable accuracy and accurate flow field construction, while for prediction outside the training range, ROM showed increased accuracy. However, in terms of flow field predictions, PINNs attained higher accuracy for the cross-stream velocity component, while ROM did so for the pressure and vorticity reconstruction. In terms of computational cost, once trained, the PINN was about 2000× faster than the FOM and the ROM about 26× faster, but PINN training took eight times longer than ROM construction. The PINN therefore becomes the more economical choice beyond roughly 65 queries, while the ROM can be preferable for fewer. However, for the tested scale-up model, these values decreased further, and the break-even point was only 8 for the PINN and 3 for the ROM, which shows that these methods can be used extensively for larger problems. 
\end{abstract}


\end{frontmatter}

\section{Introduction}
\label{sec:intro}

Flow around bluff bodies has been studied extensively due to its significance in a broad range of engineering applications, including power generation \cite{li2025review}, aerospace \cite{chowdhury2024state, basri2023computational}, hydrodynamics \cite{du2025application, ali2022numerical}, heat exchangers \cite{dabestani2024cfd}, and onshore and offshore structures \cite{latif2021experimental}. A critical parameter governing the behaviour of such structures is the drag force acting on the bluff bodies, which is linked to vortex shedding in the wake region. The resulting Vortex-Induced Vibrations (VIVs) can impose dynamic loading on engineering systems, which poses a serious risk of structural damage and fatigue failure \cite{chen2015experimental}. This has motivated several research efforts to develop mitigation strategies and predictive frameworks to address these challenges \cite{fu2025validated, zhao2025effects}. Traditionally, the benchmark reference for such flows has been established through experimental investigations \cite{constantinides2008assessment} and Full Order Models (FOMs) \cite{issa1986, qiu2017numerical}.  The latter is based on direct discretization of the incompressible Navier-Stokes equations with pressure-velocity coupling, which is implemented in finite volume packages such as OpenFOAM \cite{weller1998}. Despite their accuracy, FOMs incur high computational cost, which has driven ongoing efforts to develop more cost-effective alternatives \cite{haddadi2017cost, song2026manifold}. In recent years, Scientific Machine Learning (SciML) techniques such as Reduced Order Modelling (ROM) \cite{stabile2017pod, stabile2018}, Physics-Informed Neural Networks (PINNs) \cite{raissi2019physics, raissi2019deepviv},  Physics-Informed Neural Operators (PINOs) \cite{costa2023deep} and Digital Twins \cite{runchal2020cfd} have emerged as a promising alternative for addressing this challenge. The present study focuses on the application and comparative assessment of ROM and PINNs methodologies for flow around bluff bodies.

In this study, the first surrogate model is the projection-based ROM. In this method, proper
orthogonal decomposition (POD) is used to extract energy-optimal basis from a set of FOM snapshots ~\cite{berkooz1993}, which are made tractable for
high-dimensional CFD fields by Sirovich's method of snapshots~\cite{sirovich1987}.
The governing equations are projected onto the leading modes i.e., the Galerkin step, which
yields a small dynamical system for the modal coefficients. For the cylinder
wake, a low-dimensional Galerkin model augmented with a mean-field shift mode
already reproduces the transient and post-transient dynamics with a handful of
degrees of freedom~\cite{noack2003}. The strengths of this method are a preserved physical
structure, a very fast online stage, and excellent accuracy when the solution
lies inside the span of the snapshot ensemble \cite{bidaguren2025pod}. There are some limitations to this approach, such as the model depending entirely on FOM data; the reduced velocity and
pressure spaces do not in general satisfy a discrete inf--sup condition, so a
naive velocity-pressure projection yields an unstable saddle-point system,
which must be cured by supremizer enrichment or a pressure-Poisson-equation
(PPE) closure~\cite{stabile2018,akhtar2009}. The quadratic convective term and
closure require care while moving boundaries complicate the projection; and accuracy
degrades outside the sampled regime. The finite-volume POD--Galerkin
methodology, validated specifically on vortex shedding past a
cylinder~\cite{stabile2017} and extended to parametrized incompressible flow
with a rigorous parametric model-reduction theory~\cite{stabile2018,benner2015},
is in the scope of this study. 

The second surrogate model studied here is the PINNs, which represent the flow field as a neural network of space, time, parameters and coordinates. It is trained by minimizing the Navier--Stokes residual, which is
evaluated by automatic differentiation, together with boundary, initial and
optionally data terms~\cite{raissi2019pinn}. This results in a continuous,
mesh-free, everywhere-differentiable representation that assimilates scattered
data and unknown parameters in the same framework as a forward solve. The Reynolds number can also act as an explicit network input, and once
trained, can be queried at any point at negligible marginal cost. PINNs have
been applied across incompressible flow, from the velocity--pressure and
vorticity--velocity formulations of NSFnets~\cite{jin2021nsfnets} to the
data-assimilation setting of hidden fluid mechanics~\cite{raissi2020hfm} and
to low-Reynolds-number cylinder flow specifically~\cite{ang2023}. PINNs have been the subject of many studies and reviews~\cite{cai2021review,karniadakis2021}. PINNs also come with limitations. For instance, PINNs suffer from spectral bias against high-wavenumber wake
structures~\cite{tancik2020}, from unbalanced back-propagated gradients across
loss terms~\cite{wang2021gradient}, and from a violation of temporal causality
that lets the optimizer satisfy late times before early ones are
resolved~\cite{wang2024causality}. It is observed that the soft Partial Differential Equation (PDE) penalty can settle the
network into a wrong low-loss basin~\cite{krishnapriyan2021}. For the
cylinder wake, the failure is concrete: a data-free PINN does not spontaneously
shed; it relaxes to the steady symmetric solution, and even a
data-driven PINN sustains shedding only while data are present~\cite{chuang2023}.
Robust training therefore requires explicit countermeasures including Fourier-feature
input embeddings~\cite{tancik2020}, curriculum or causal weighting of the
residual~\cite{wang2024causality,krishnapriyan2021}, and residual-based
adaptive sampling~\cite{wu2023rad}. Moving boundaries add a further layer; the
deep-learning-of-VIV formulation writes the residual in a frame attached to
the body so the geometry stays fixed~\cite{raissi2019deepviv}, and more recent
work couples PINNs to moving immersed-boundary data~\cite{sundar2024}.

\begin{figure}[!htbp]
\centering
\includegraphics[width=1.0 \linewidth]{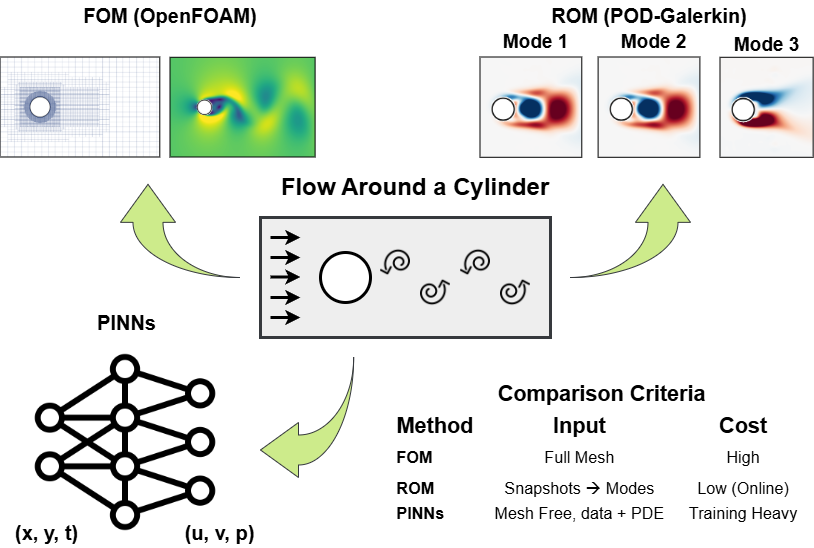}
\caption{Graphical representation of the comparison of FOM, ROM and PINNs for flow around a cylinder}
\label{fig:graph_abs}
\end{figure}

Where, then, is the gap? Surveys of machine learning for fluid
mechanics~\cite{brunton2020} and the few studies that genuinely combine
projection-based ROM with PINNs~\cite{hijazi2023} still treat the two
methods separately, and almost always on a stationary problem at a single
operating point. Although FOM, POD--Galerkin ROM, and PINNs have each been
investigated for cylinder-flow problems, a unified parametric
comparison of all three approaches under identical geometry, and an identical
Reynolds-number range and an unseen interpolation and extrapolation Reynolds number remains unexplored. This paper directly addresses this gap and provides a graphical illustration in \ref{fig:graph_abs}. Crucially, the surrogates are constructed from the identical set of six FOM solutions which are generated by the same solver on the same mesh. Thus, the data, geometry and evaluations are fixed; the only difference between the two surrogates is how the governing equations are embedded in the two methods. In ROM, they are embedded through Galerkin projection, while in PINNs through a residual penalty in the loss function. Unlike many comparisons of learned PDE solvers \cite{mcgreivy2024weak}, our setup ensures that differences in accuracy, extrapolation or cost reflect the method itself rather than the data or discretization.. The main contributions of the study are:
\begin{enumerate}
\item A unified benchmark framework comparing a finite-volume FOM, a
parametric POD--Galerkin ROM (PPE closure) and a parametric PINN for cylinder
flow under one set of metrics such as velocity, pressure, vorticity, drag, lift,
Strouhal number and computational cost.
\item A static-cylinder comparison over $Re\in[200,250]$, trained at
$Re\in\{200,\dots,250\}$ in steps of $10$ and validated at an
interpolated and extrapolated Reynold number.

\item A critical assessment of where each method is
preferable, including an explicit statement of where each fails.
\end{enumerate}

The remainder of the paper is organized as follows.
Section~\ref{sec:gov} states the governing equations and configurations while
Sections~\ref{sec:fom}--\ref{sec:pinn} describe the FOM and the parametric ROM. 
Section ~\ref{sec:results} reports the results and discussions, and section \ref{sec:concl} discusses, bounds, concludes and gives future directions.

\section{Problem Definition and Methodology}
\label{sec:gov}

All quantities are non-dimensionalised with the cylinder diameter $D$, the
free-stream speed $U_\infty$ and the convective time $D/U_\infty$, so that the
incompressible Navier--Stokes equations read
\begin{align}
\nabla\!\cdot\mathbf{u} &= 0, \label{eq:cont}\\
\frac{\partial \mathbf{u}}{\partial t}
   + (\mathbf{u}\!\cdot\!\nabla)\mathbf{u}
   &= -\nabla p + \frac{1}{Re}\,\nabla^2\mathbf{u},
   \qquad Re=\frac{U_\infty D}{\nu}, \label{eq:mom}
\end{align}
with velocity $\mathbf{u}=(u,v)$, kinematic pressure $p$, and
$\nu$ the kinematic viscosity. The Reynolds number is varied over
$Re\in[200,250]$. For the finite-volume campaign we used
$\nu=0.005$ and $D=1$ by setting the inlet speed $U_\infty=Re\,\nu$, so that
$U_\infty\in[1.0,1.25]$ and, after non-dimensionalization by each case's own
$U_\infty$, every case shares a unit free stream and $Re$ is the clean
parameter.

\begin{figure}[!htbp]
\centering
\includegraphics[width=0.90\linewidth]{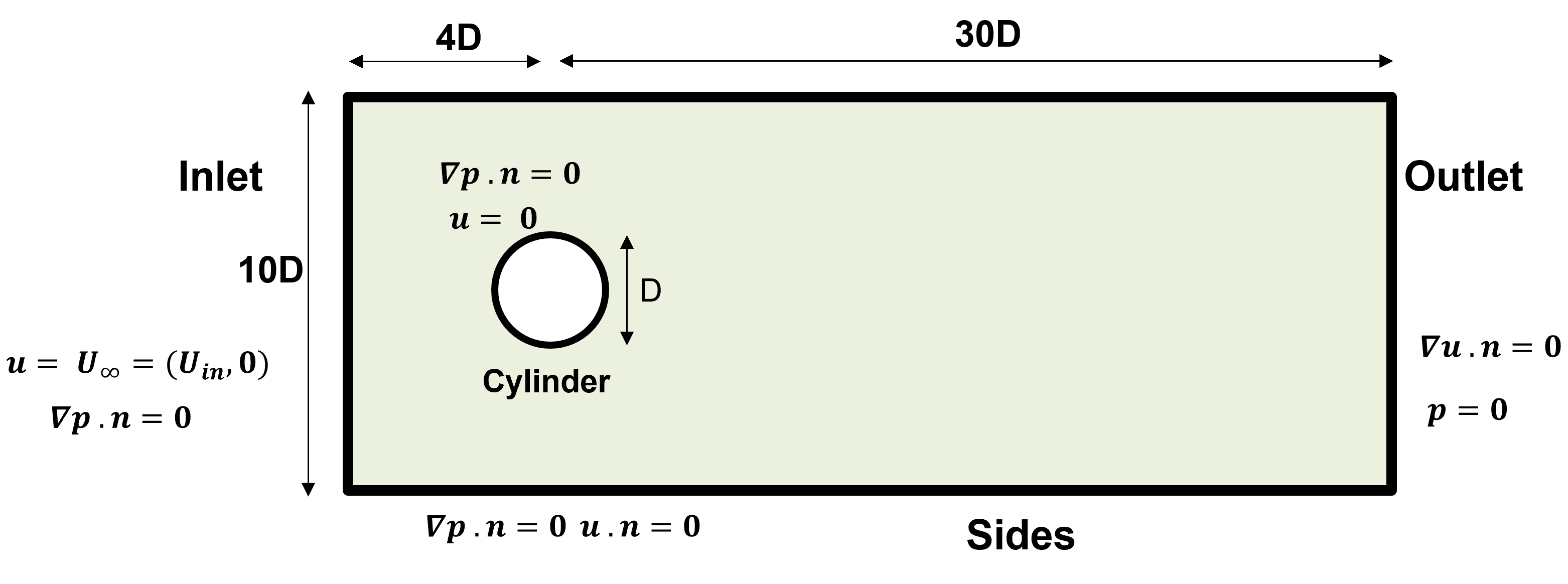}
\caption{Computational Domain for FOM, ROM and PINNs}
\label{fig:dom}
\end{figure}

The cylinder of diameter $D$ is centered at the origin in a rectangular domain
$x\in[-4,30]D$, $y\in[-5,5]D$, with the inlet $4D$ upstream and the outlet
$30D$ downstream. The boundary conditions are standard for an external
bluff-body flow: a uniform Dirichlet inlet velocity $\mathbf{u}=(U_\infty,0)$
with zero normal pressure gradient; a zero-gradient (convective) outlet
velocity with Dirichlet $p=0$; lateral far-field/slip boundaries; and a
no-slip wall $\mathbf{u}=\mathbf{u}_{\mathrm{wall}}$ on the cylinder. For
unsteady runs, the initial condition is the uniform free stream, with the
developed periodic regime reached after the start-up transient is convected
out of the domain. The domain and boundary conditions are represented in Fig. \ref{fig:dom}.

\subsection{Full-order model}
\label{sec:fom}

\begin{figure}[!htbp]
\centering
\includegraphics[width=0.90\linewidth]{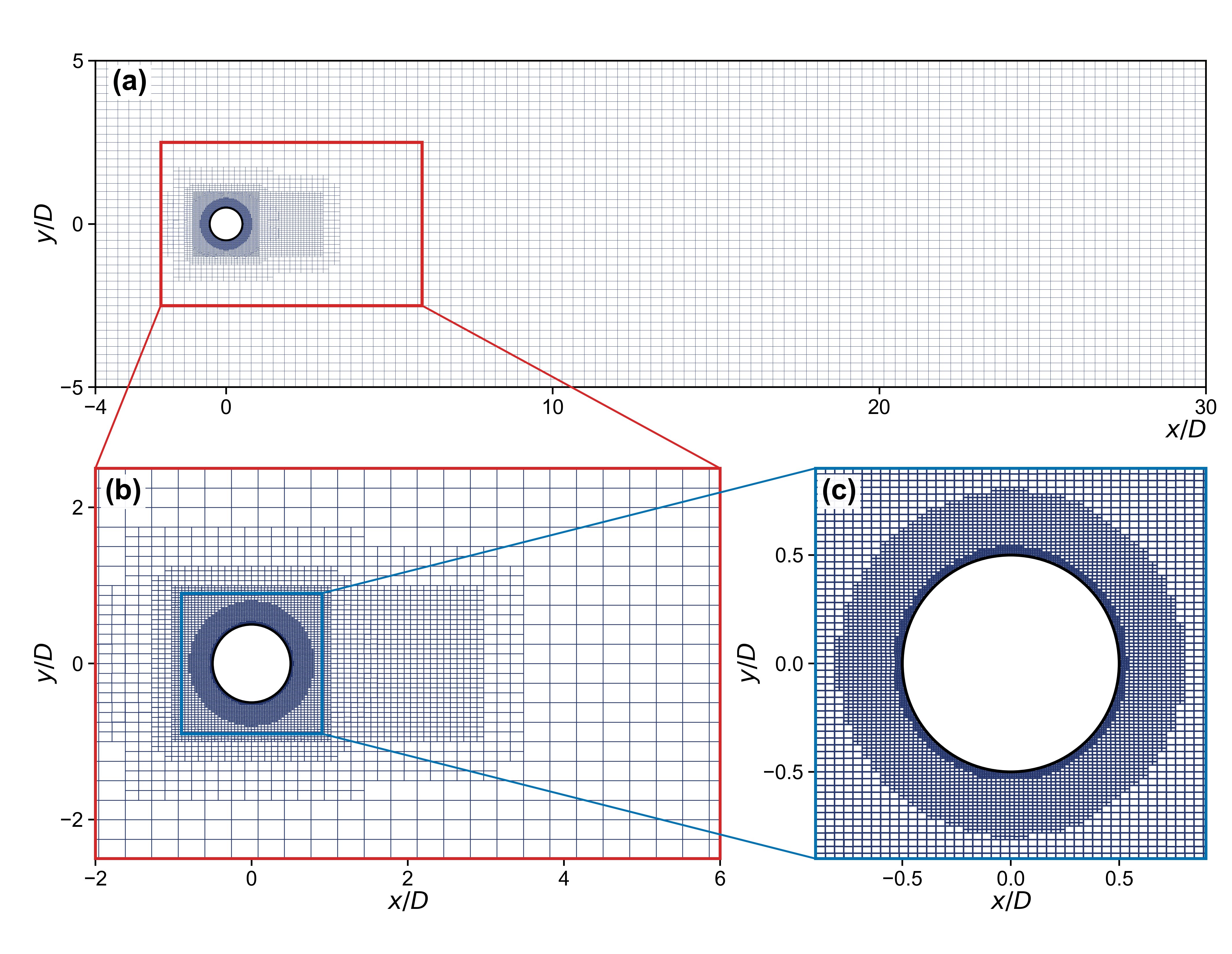}
\caption{Mesh for flow around cylinder case with (a) showing the full mesh, (b) zoomed-in mesh, and (c) showing the mesh refinement region around the cylinder}
\label{fig:mesh}
\end{figure}

The FOM is the cell-centered finite-volume discretizations of
Eqs.~\eqref{eq:cont}--\eqref{eq:mom} in OpenFOAM~\cite{weller1998}, solved with
the transient \texttt{pimpleFoam} solver. The mesh is generated on the
background block $x\in[-4,30]D$, $y\in[-5,5]D$ with a body-conforming
refinement around the cylinder (\texttt{snappyHexMesh}), giving
$\mathcal{O}(1.2\times10^{4})$ cells; the spanwise direction is a single cell
(two-dimensional). The mesh for our case is shown in Fig. \ref{fig:mesh} with the refinement section highlighted. Time integration uses the PIMPLE algorithm, a hybrid of
SIMPLE and PISO operator splitting~\cite{issa1986}, with three pressure
correctors and one non-orthogonal corrector per step; the pressure equation is
solved with a geometric-algebraic multigrid (GAMG) solver and the momentum
equation with a smooth (Gauss--Seidel) solver. We have then used a fixed time step
$\Delta t=5\times10^{-3}$ which keeps the Courant number below unity. The simulation
is run until the initial transient has left the domain and a statistically
periodic shedding state is reached. Force coefficients are obtained by integrating pressure and viscous traction over the cylinder surface, and the Strouhal number is obtained from a wake-velocity probe at $(3D,0)$. A mesh- and time-step-refinement check confirms that the
integral loads and the Strouhal number are converged at this resolution.

For each training Reynolds number $Re\in\{200,210,220,230,240,250\}$ a
developed-regime run provides $201$ uniformly spaced snapshots of velocity and
pressure spanning several shedding cycles. Independent runs at the
held-out $Re= 215, 225, 235, 255,  260 $ provide the validation reference. The FOM data at the held-out Reynolds numbers is used only for validation, i.e. it is never seen by the ROM or the PINN during training. All simulations i.e., FOM, ROM and PINNs were performed on a workstation equipped with an Intel Core i5
(10th generation) CPU and an NVIDIA GTX 1650 GPU.

The FOM was validated against the reference cylinder study of Stabile et
al.~\cite{stabile2017}, which was then used for the ROM and PINNs studies. The  Strouhal number of both studies was compared and was found to be in close agreement. The 
reference reports this frequency over $Re=100$ to $200$, and reading its curve
at $Re=200$, the one Reynolds number shared with the present training band,
gives $St\approx0.20$. The FOM returns $St=0.205$ at the same point, so the Strouhal numbers of both studies were compared and found to agree to within a few per cent.

\subsection{Parametric POD--Galerkin reduced-order model}
\label{sec:rom}
The method is the classical POD--Galerkin reduced-order model with a
pressure Poisson equation closure and a lifting-function treatment of the
non-homogeneous inlet boundary condition, in the finite-volume formulation of
Stabile and Rozza~\cite{stabile2018} as implemented in the ITHACA-FV
library, with the cylinder benchmark following~\cite{stabile2017}. The
computation is split into an offline stage, performed once from the training
snapshots, and an online stage that evaluates the model at any queried inlet
velocity in seconds. Since the viscosity and the cylinder diameter are fixed,
the Reynolds number is proportional to the inlet velocity and the model is
parametrized directly by $U_{in}$.

\subsubsection*{Lifting function and exact affine parametrization}
The inlet condition $\mathbf{u}|_{\Gamma_{in}}=(U_{in},0)$ is non-homogeneous
and parameter dependent, and a POD basis built directly from such snapshots
would mix the boundary data with the flow dynamics. We remove it with a
divergence-free lifting function $\mathbf{u}_L(\mathbf{x})$, computed once
from an auxiliary Stokes-type problem and normalized so that
$\mathbf{u}_L|_{\Gamma_{in}}=1$. Every velocity snapshot is then homogenized,
\begin{equation}
\mathbf{u}'_k(\mathbf{x})
   = \mathbf{u}_k(\mathbf{x}) - U_{in,k}\,\mathbf{u}_L(\mathbf{x}),
\label{eq:lift}
\end{equation}
so that $\mathbf{u}'_k$ satisfies homogeneous conditions on the inlet. The
online velocity ansatz becomes
\begin{equation}
\mathbf{u}(\mathbf{x},t;U_{in})
   = U_{in}\,\mathbf{u}_L(\mathbf{x})
   + \sum_{i=1}^{N_u} a_i(t)\,\boldsymbol{\varphi}_i(\mathbf{x}).
\label{eq:ansatz}
\end{equation}
Because $U_{in}$ multiplies $\mathbf{u}_L$ linearly, the parametric dependence
of the boundary condition is affine and exact. No reduced operator depends on
$U_{in}$, and the same precomputed operators are valid at any queried
velocity. This structural property is what later makes parameter
extrapolation well posed, since the reduced dynamical system remains
meaningful physics outside the training interval and only the coverage of the
POD basis degrades.

\subsubsection*{Proper orthogonal decomposition}
POD is applied by the method of snapshots~\cite{sirovich1987} with the
$L^2(\Omega)$ inner product $(\mathbf{a},\mathbf{b})=\int_\Omega
\mathbf{a}\cdot\mathbf{b}\,d\Omega$. The homogenized snapshots from all six
training velocities are pooled into a single correlation matrix,
\begin{equation}
C_{kl} = \frac{1}{N_s}\,(\mathbf{u}'_k,\mathbf{u}'_l),
\qquad C\,\mathbf{q}_i = \lambda_i\,\mathbf{q}_i,
\label{eq:pod}
\end{equation}
and the velocity modes are assembled as
$\boldsymbol{\varphi}_i=\sum_k q_{i,k}\,\mathbf{u}'_k/\sqrt{\lambda_i N_s}$,
orthonormal in $L^2$. The same procedure applied to the raw pressure
snapshots yields the pressure modes $\psi_i$. We retain $N_u=30$ velocity and
$N_p=30$ pressure modes, capturing more than $99.9\%$ of the snapshot energy
for both fields across the whole parametric snapshot set. Mode-count studies
showed that 15 modes lose the limit-cycle dynamics while 50 modes add cost
with no accuracy gain.

\subsubsection*{Galerkin projection with pressure Poisson closure}
Substituting Eq.~\eqref{eq:ansatz} and $p=\sum_k b_k\,\psi_k$ into the
governing equations and projecting the momentum equation onto the velocity
modes gives the reduced momentum equation
\begin{equation}
M\dot{\mathbf{a}} = \nu\,B\,\mathbf{a}
   - \mathbf{a}^{\!\top}\!C\,\mathbf{a} - K\mathbf{b},
\label{eq:rom-mom}
\end{equation}
with $M_{ij}=(\boldsymbol{\varphi}_i,\boldsymbol{\varphi}_j)$,
$B_{ij}=(\boldsymbol{\varphi}_i,\nabla^2\boldsymbol{\varphi}_j)$,
$K_{ij}=(\boldsymbol{\varphi}_i,\nabla\psi_j)$ and the third-order convection
tensor
$C_{ijk}=(\boldsymbol{\varphi}_i,\nabla\cdot(\boldsymbol{\varphi}_j\otimes
\boldsymbol{\varphi}_k))$. The lifting function is included as the zeroth
basis element, so the first reduced degree of freedom is constrained to
$a_0=U_{in}$ and the boundary condition is enforced exactly at the reduced
level. Pressure is closed by projecting the pressure Poisson equation
$\nabla^2 p=-\nabla\cdot\nabla\cdot(\mathbf{u}\otimes\mathbf{u})$ onto the
pressure modes, giving the reduced linear system
\begin{equation}
D\,\mathbf{b} = \mathbf{a}^{\!\top} G\,\mathbf{a} - \nu\,N\,\mathbf{a}
   + \text{boundary terms},
\label{eq:rom-ppe}
\end{equation}
with $D_{ij}=(\nabla\psi_i,\nabla\psi_j)$; the complete term inventory,
including the boundary integrals, follows~\cite{stabile2018}. All matrices
and tensors in Eqs.~\eqref{eq:rom-mom} and~\eqref{eq:rom-ppe} are assembled
once offline from the finite-volume operators, consistently with the FOM
discretizations. The reduced system is integrated in time with the same
second-order backward differencing scheme and the same time step
$\Delta t = 5\times10^{-3}$~s as the FOM, and the coupled nonlinear system at
each step is solved with a Newton--Powell hybrid method. The online cost is
independent of the mesh size, since the dense reduced problem has dimension
$N_u+N_p+1=61$.

\subsubsection*{Online phase and test campaign}
For a queried velocity $U^{*}_{in}$ the reduced initial state is the $L^2$
projection of one training snapshot from the nearest training velocity onto
the POD basis, a realistic surrogate-usage protocol that uses no information
from any FOM at the queried parameter. The ROM is then integrated over the
same time window as the reference; the full fields are reconstructed from
Eq.~\eqref{eq:ansatz} at every export time, and the force coefficients are
computed by integrating the reconstructed pressure and viscous stresses on
the cylinder wall. The predictive capability is assessed at five unseen
inlet velocities, three interpolation cases at $Re=225$, $235$ and $245$ in
the gaps between training parameters, and two extrapolation cases at
$Re=255$ and $260$, lying $2\%$ and $4\%$ beyond the upper edge of the
training range. Each test is validated against a dedicated FOM simulation at
the same parameter, produced with the identical from-rest protocol as the
training runs.
\subsection{Parametric physics-informed neural network}
\label{sec:pinn}

The PINN is built on the PINA library (\texttt{pina-mathlab}~0.2.x) over
PyTorch. It was noted that a data-free PINN of the cylinder wake relaxes to the steady
symmetric solution rather than shedding~\cite{chuang2023}, the current model
is data-driven in the spirit of hidden fluid mechanics~\cite{raissi2020hfm}. This means that the
network is anchored to scattered FOM samples and simultaneously satisfies
the Navier--Stokes residual, which makes the unsteady wake the solution the
optimizer actually finds. We therefore refer to it as a hybrid parametric
PINN, the details of which are given in Tab. \ref{tab:pinn_architecture}.

\begin{table}[!htbp]
\centering
\caption{PINN network architecture and input configuration.}
\label{tab:pinn_architecture}
\begin{tabularx}{\textwidth}{l X}
\hline
\textbf{Component} & \textbf{Specification} \\
\hline
Network mapping & $\mathcal{N}:(x,y,t,Re)\mapsto(u,v,p)$ \\
Architecture & Fully connected MLP \\
Activation function & $\tanh$ \\
Width & 128 \\
Depth & 5 \\
Spatial coordinate normalization & Hard-normalized to $[-1,1]$ \\
Input embedding & Random Fourier-feature embedding \\
Fourier features & 64 \\
Fourier bandwidth ($\sigma$) & 2 \\
Purpose of embedding & Mitigate spectral bias against $\sim\!5D$-wavelength wake~\cite{tancik2020} \\
\hline
\end{tabularx}
\end{table}

\begin{figure}[!htbp]
\centering
\includegraphics[width=0.80\linewidth]{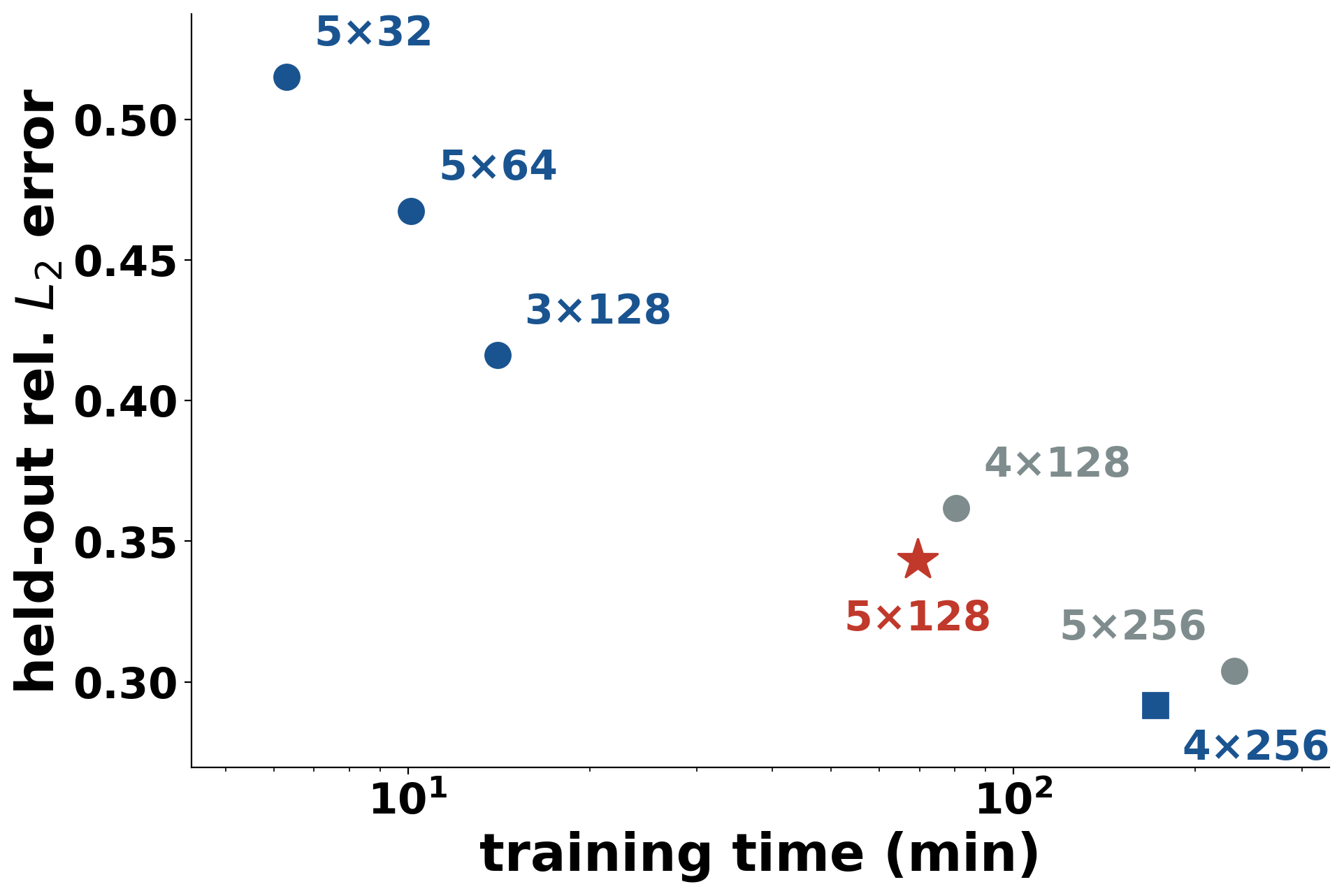}
\caption{L2 Loss vs Training Time plot for the choice of network for PINNs}
\label{fig:network}
\end{figure}

The PINNs architecture was selected via an empirical model-selection study in which the forward problem at \(\mathrm{Re}=200\) was trained repeatedly across a range of network depths and widths, while holding the loss formulation, training dataset, and optimizer budget fixed. Figure \ref{fig:network} reports the held-out relative \(L_2\) error as a function of training time. Increasing the model capacity from a \(5\times 32\) to a \(5\times 128\) architecture decreases the error from approximately 0.52 to 0.34, concomitant with an increase in training time from approximately 6 to 70 minutes. For capacities beyond \(5\times 128\), the marginal gains are limited: a \(4\times 256\) network reduces the error by approximately 15\% (to 0.29). Still, it requires roughly 2.5\(\times\) longer training, whereas a \(5\times 256\) network further increases computational cost without improving accuracy. Accordingly, the \(5\times 128\) architecture was selected as the most favorable accuracy–cost compromise, consistent with the Pareto front and labeled in the plot below.

Each Reynolds number sheds at its own frequency $St(Re)$ and has its own arbitrary
start-up phase. This pools raw time across Reynolds numbers and would force the
network to interpolate between unrelated phases and collapse to the time-mean
field. We therefore harvest each FOM run over exactly one shedding period,
align it to a common physical event (an upward zero-crossing of the wake-probe
cross-stream velocity), and store time as a phase $t\in[0,1)$. The shedding period is measured when the flow is fully developed, i.e., after the initial buildup and transient phase. The physical
time derivative carries the frequency, $\partial/\partial t_{\mathrm{phys}}=
St(Re)\,\partial/\partial t$, with $St(Re)=a+b\,Re$ fitted to the measured FOM
frequencies and evaluated per collocation point. The residual then reads
\begin{align}
r_c   &= u_x + v_y, \nonumber\\
r_{mx}&= St(Re)\,u_t + u\,u_x + v\,u_y + p_x - \tfrac{1}{Re}\nabla^2 u, \label{eq:pinn-res}\\
r_{my}&= St(Re)\,v_t + u\,v_x + v\,v_y + p_y - \tfrac{1}{Re}\nabla^2 v, \nonumber
\end{align}
so that $1/Re$ enters per point through the viscous term, and the explicit
coupling lets the PDE regularize the field at the unseen Reynolds number.
The frequency is factored out by construction, so $St(Re)$ is a FOM-fit input,
not a network output; the held-out \emph{field} and \emph{force} comparisons,
not the frequency, are the generalization evidence (the $St(Re)$ fit is
validated separately against the independent FOM).

\paragraph{Loss and training.}
The loss is a weighted sum of a data term anchoring $(u,v,p)$ to the FOM
snapshots, a no-slip term on the cylinder surface, and the Navier--Stokes
residual~\eqref{eq:pinn-res} on interior collocation points,
\begin{equation}
\mathcal{L}=\lambda_d\mathcal{L}_{\mathrm{data}}
           +\lambda_b\mathcal{L}_{\mathrm{wall}}
           +\lambda_r\mathcal{L}_{\mathrm{PDE}},
\label{eq:pinn-loss}
\end{equation}
with $(\lambda_d,\lambda_b,\lambda_r)=(10,10,1)$ chosen to balance the
back-propagated gradients of the data and physics terms~\cite{wang2021gradient}. Further detail for the training is given in Tab. \ref{tab:pinn_training_config}. This optimizer combination was chosen as it has been shown to outperform Adam alone in training PINNs, and is widely adopted for this class of problems \citep{rathore2024challenges, rao2020physics}.

\begin{table}[!htbp]
\centering
\small
\caption{PINN sampling and optimization configuration. }
\label{tab:pinn_training_config}
\begin{tabularx}{\textwidth}{l l X}
\hline
\textbf{Category} & \textbf{Parameter} & \textbf{Value} \\
\hline
\multirow{6}{*}{Sampling}
 & Reynolds number range & Continuous over $[200,250]$ (incl.\ unseen value) \\
 & Supervision window & $x\in[-2,10]D$, $y\in[-3,3]D$ (cropped wake) \\
 & Phase snapshots per training $Re$ & 24 \\
 & Data points & $3\times10^4$ \\
 & Interior collocation points & $3\times10^4$ \\
 & Cylinder (wall) points & $4\times10^3$ \\
\hline
\multirow{2}{*}{Optimization}
 & Stage 1 (70 percent epochs)  & Adam, learning rate $10^{-3}$, multi-step decay \\
 & Stage 2 (30 percent epochs) & L-BFGS \\
\hline
\end{tabularx}
\end{table}

Drag and lift are computed by integrating the
surface traction
$t_i=-p\,n_i+Re^{-1}(\partial_j u_i+\partial_i u_j)n_j$ over the exact smooth
circle by automatic differentiation. All inputs ($x,y,t,Re$) and outputs
($u,v,p$) are normalized, the pressure being defined up to an additive gauge
fixed to zero spatial mean per snapshot.

\begin{figure}[!htbp]
\centering
\includegraphics[width=1.0\linewidth]{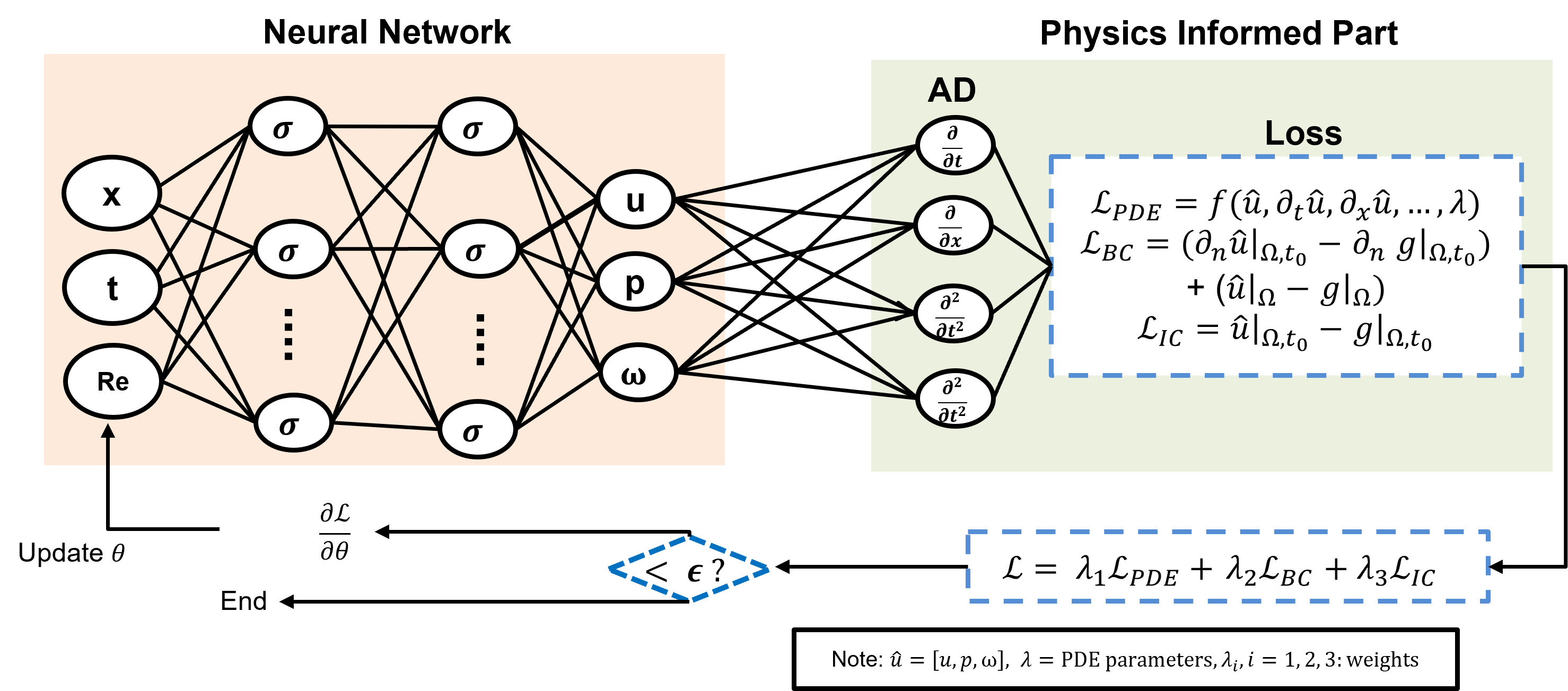}
\caption{Schematic of our Physics-Informed Neural Network. A fully connected Neural Network with space coordinates, time and Reynold number (x, t, Re) as inputs, which is used to approximate the Multiphysics solutions.}
\label{fig:pinns}
\end{figure}

\section{Results and discussion}
\label{sec:results}

We assess the three solvers, i.e., the finite-volume full-order model (FOM,
\texttt{pimpleFoam}), the POD--Galerkin reduced-order model (ROM), and the
parametric physics-informed neural network (PINN), across the laminar
vortex-shedding regime $\mathrm{Re}\in[200,250]$. The comparison is organized
into a qualitative assessment of the instantaneous wake fields
(Sec.~\ref{sec:res-fields}), a quantitative field-error analysis
(Sec.~\ref{sec:res-errors}), the integral force coefficients
(Sec.~\ref{sec:res-forces}), the out-of-distribution extrapolation behaviour
(Sec.~\ref{sec:res-errors}, Sec.~\ref{sec:res-forces}), and finally the computational economy and training
convergence of the surrogate models (Sec.~\ref{sec:res-cost}). 

\subsection{Instantaneous wake-field structure}
\label{sec:res-fields}

\begin{figure}[!htbp]
  \centering
    \includegraphics[width=\linewidth]{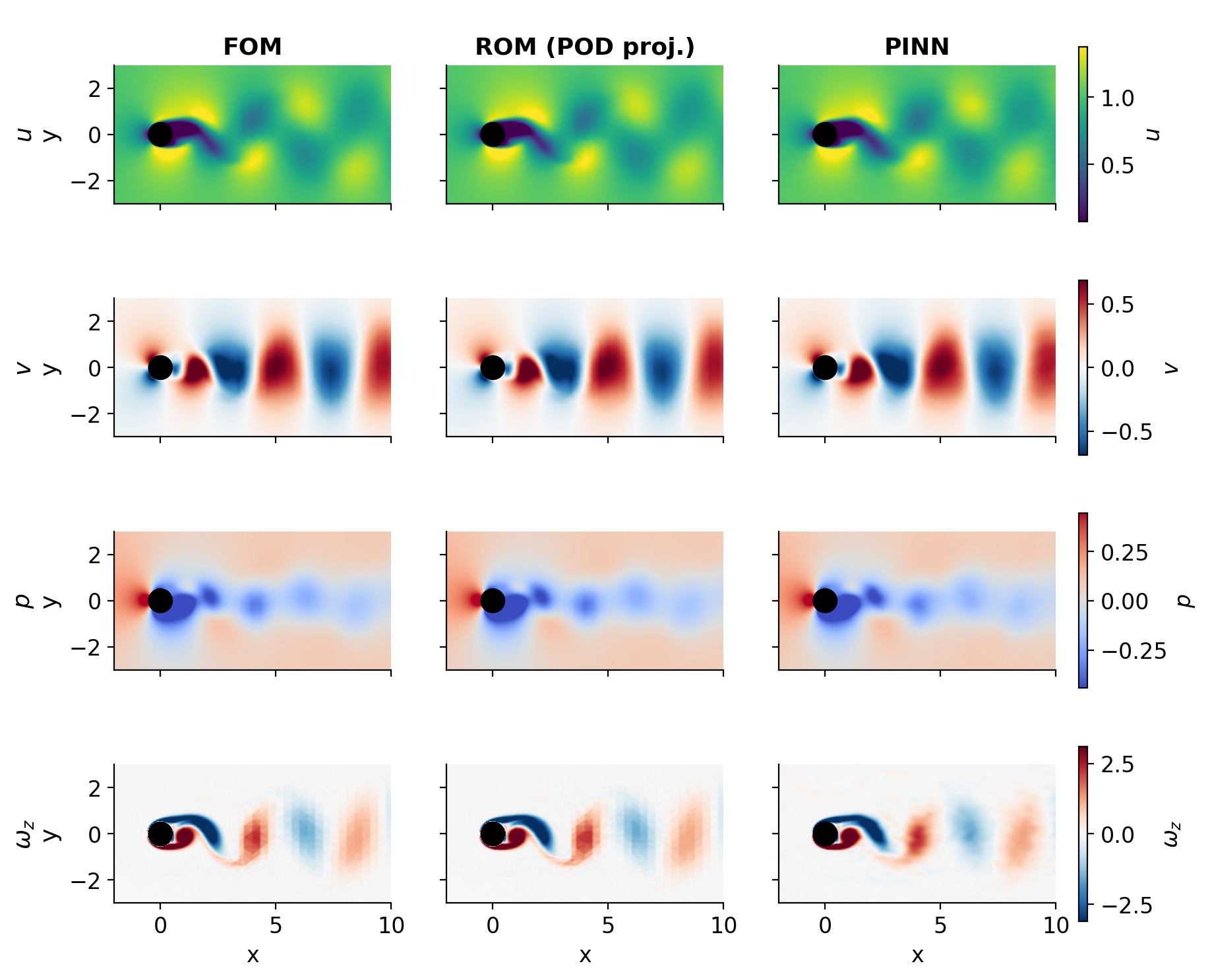} 
  \caption{3-way (FOM vs ROM vs PINNs) comparison for velocity, pressure and vorticity contours at training Re of 250 and 0.75 phase}
  \label{fig:res250}
\end{figure}

\begin{figure}[!htbp]
  \centering
    \includegraphics[width=\linewidth]{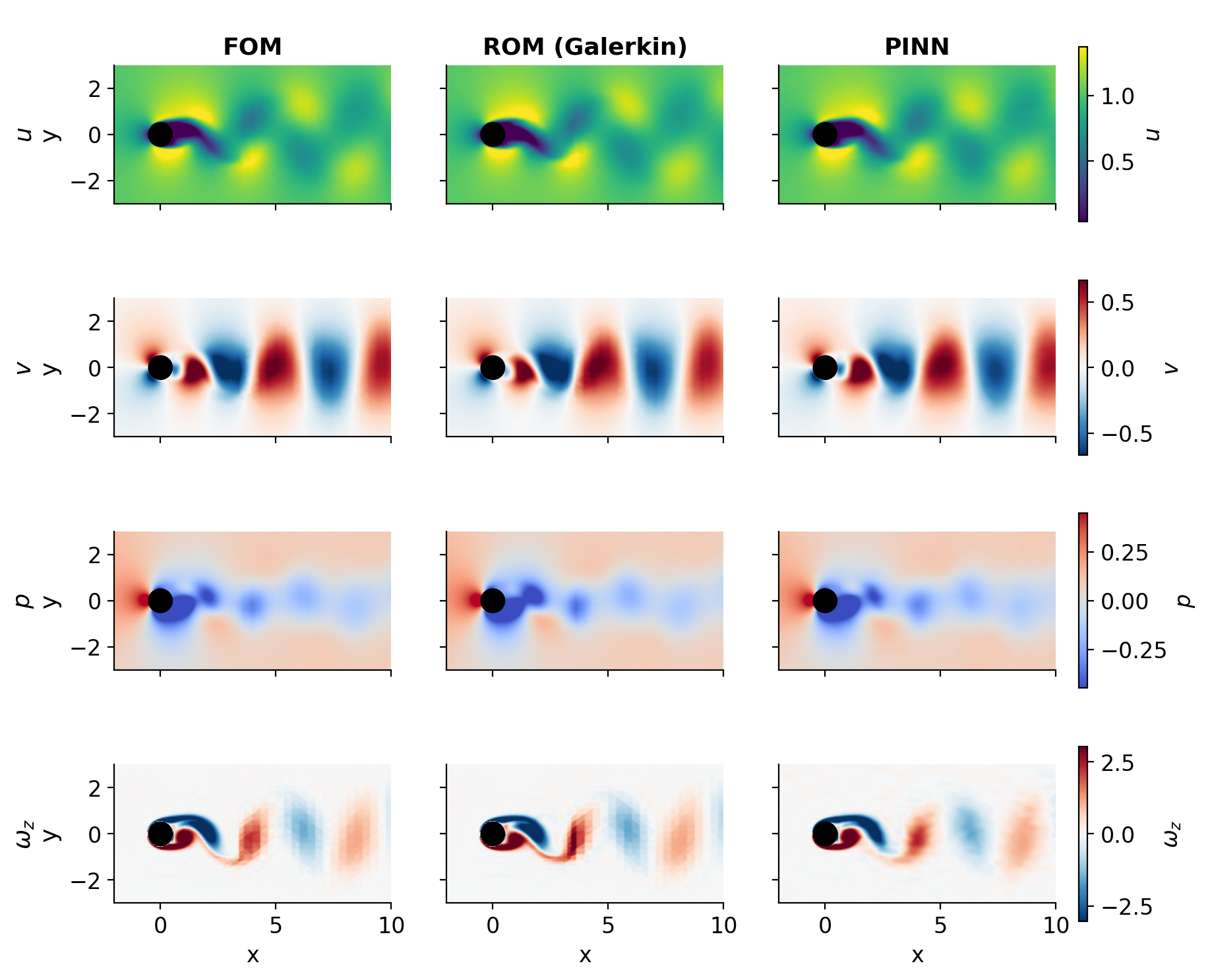} 
  \caption{3-way (FOM vs ROM vs PINNs) comparison for velocity, pressure and vorticity contours at interpolation Re of 225 and 0.75 phase}
  \label{fig:res225}
\end{figure}

\begin{figure}[!htbp]
  \centering
    \includegraphics[width=\linewidth]{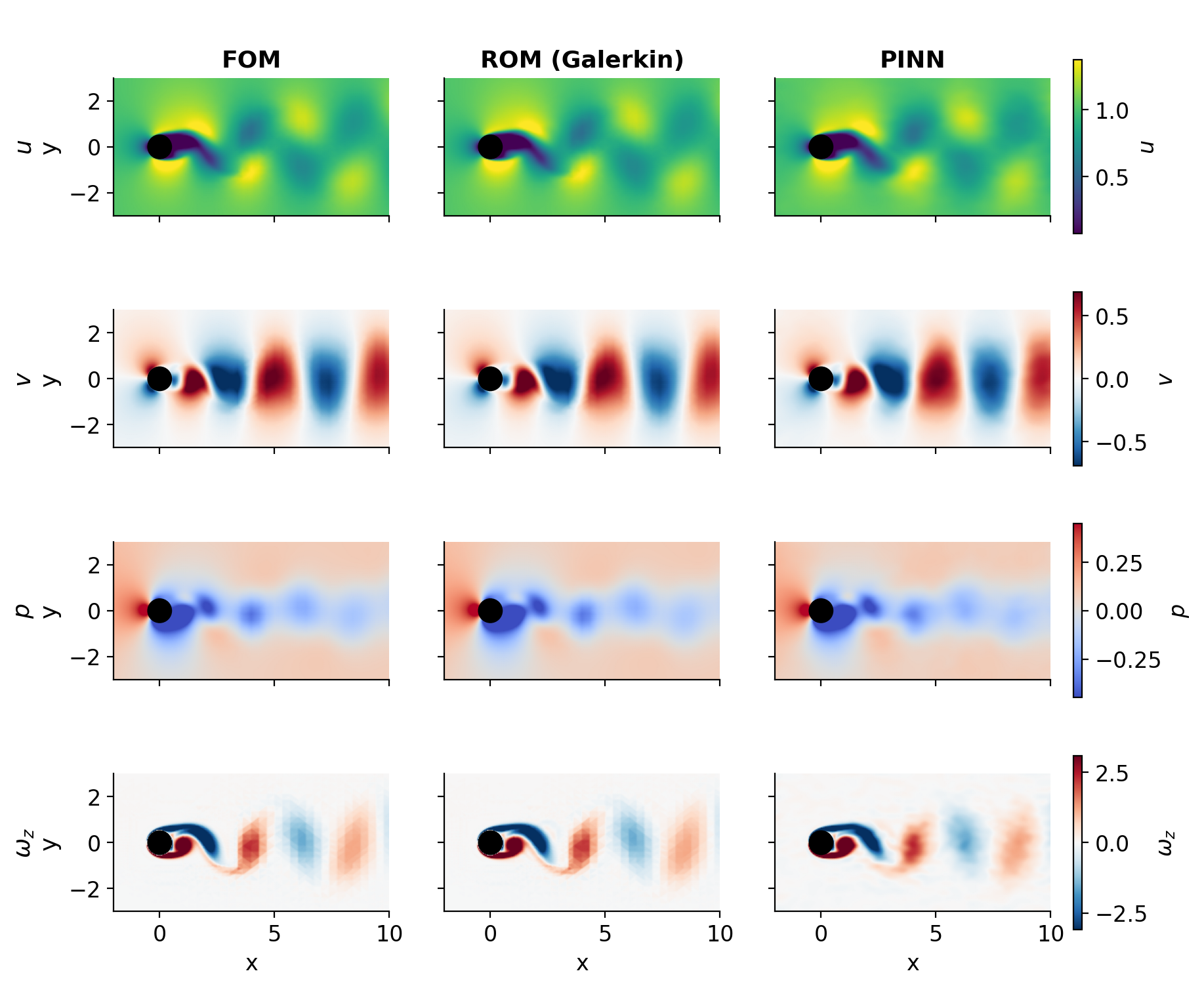} 
  \caption{3-way (FOM vs ROM vs PINNs) comparison for velocity, pressure and vorticity contours outside the training range, i.e., Re 255 and 0.75 phase}
  \label{fig:res255}
\end{figure}

The streamwise velocity $u$, the cross-stream velocity $v$, the kinematic
pressure $p$ and the spanwise vorticity $\omega_z$ for one shedding period,
at the training Reynolds number $Re=250$, the unseen interpolation station
$Re=225$, and the unseen extrapolation station $Re=255$ are shown in
Figures~\ref{fig:res250}, \ref{fig:res225} and~\ref{fig:res255},
respectively. All three cases are aligned phase-wise by an upward
zero-crossing of the wake probe signal. In each of the cases, the canonical
von K\'arm\'an street has been reproduced, and both surrogates agree with the
FOM in essentially the same way as the in-sample case; it shows that both
the residual-constrained generalization of the ROM and the PINN generalize
smoothly from the training band. From a qualitative point of view, the FOM
and PINN fields look visually indistinguishable in the near and intermediate
wake region ($x\lesssim 6$), with both vortex core spacing and shear layer
meandering being reproduced identically, while the PINN reproduces the
vorticity braids sharply without introducing any spurious oscillations that
a spectral approximation would create.

\subsection{Quantitative field accuracy}
\label{sec:res-errors}

\begin{figure}[!htbp]
  \centering
  \begin{subfigure}{0.95\linewidth}
    \centering
    \includegraphics[width=\linewidth]{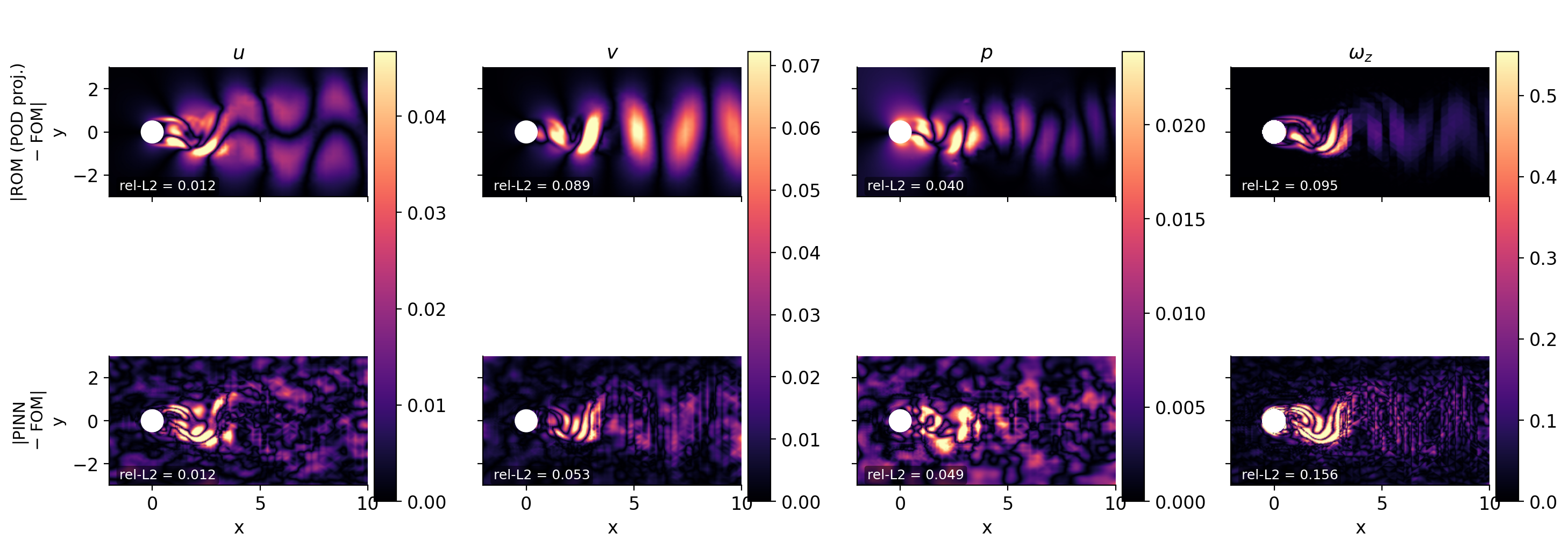}
    \caption{$\mathrm{Re}=250$ (in-sample).}
    \label{fig:err250}
  \end{subfigure}\\[4pt]
  \begin{subfigure}{0.95\linewidth}
    \centering
    \includegraphics[width=\linewidth]{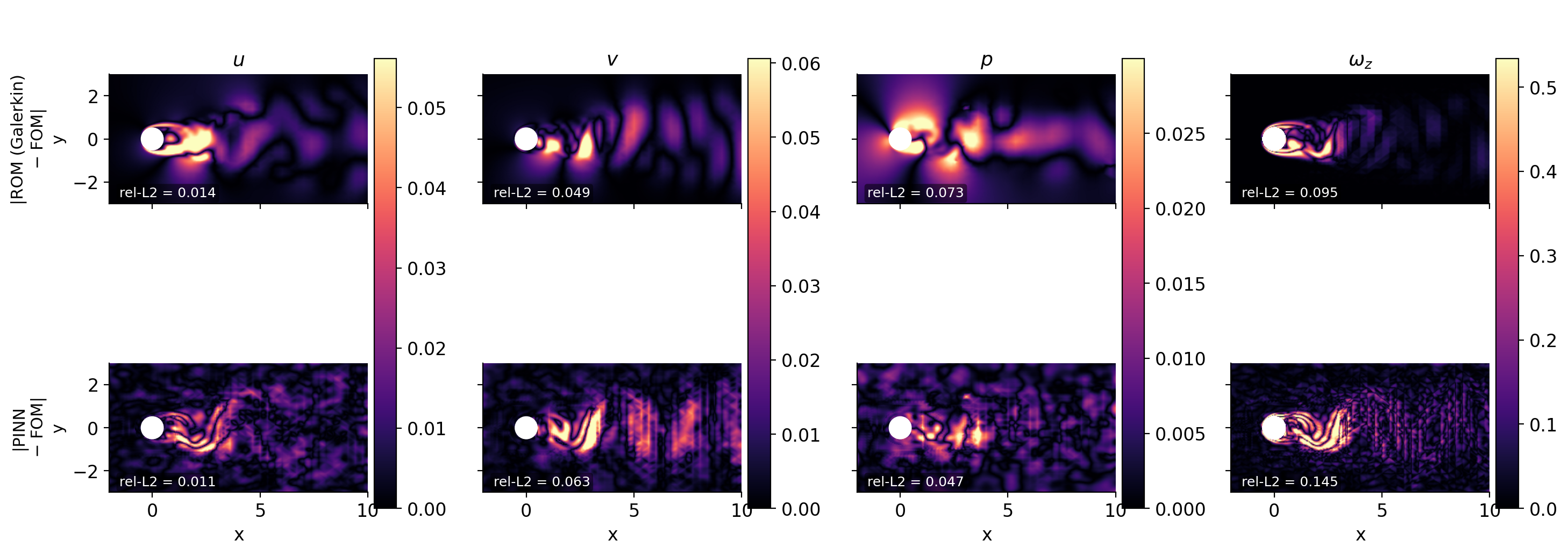}
    \caption{$\mathrm{Re}=225$ (unseen / interpolation).}
    \label{fig:err225}
  \end{subfigure}
  \begin{subfigure}{0.95\linewidth}
    \centering
    \includegraphics[width=\linewidth]{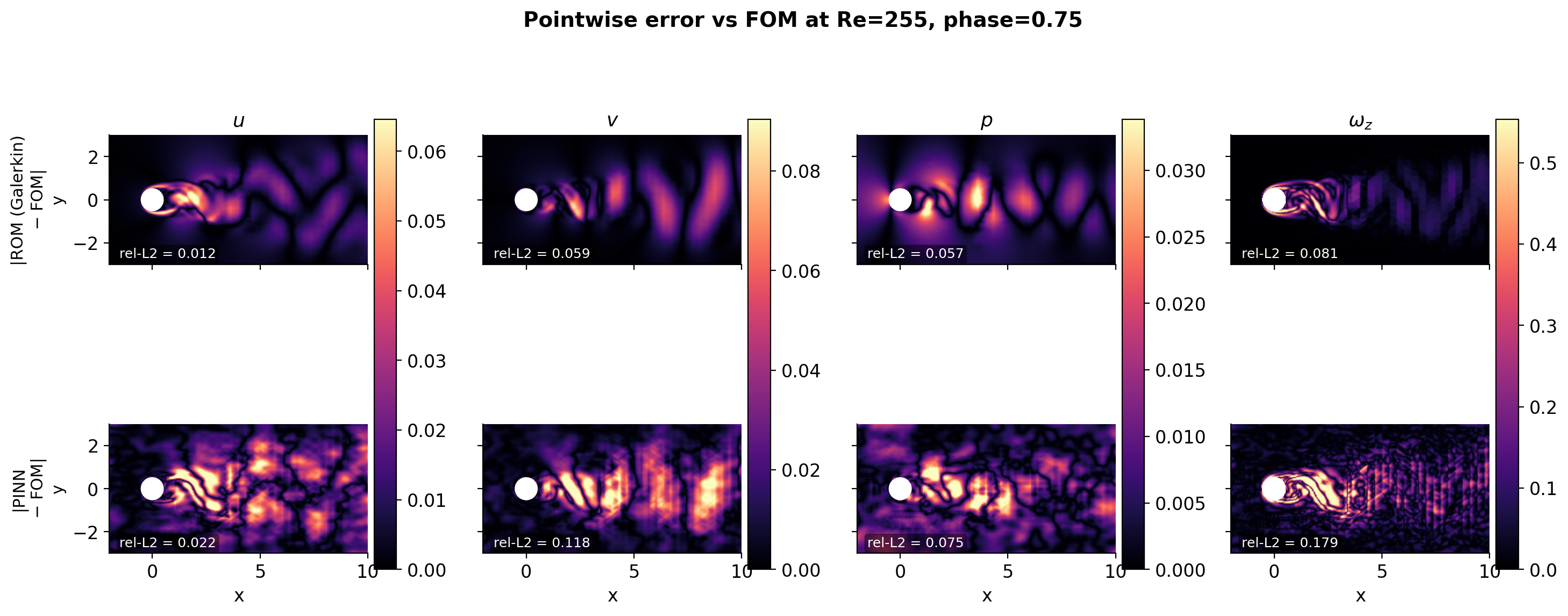}
    \caption{$\mathrm{Re}=255$ (unseen / extrapolation).}
    \label{fig:err225}
  \end{subfigure}
  \caption{Point wise absolute-error fields $|q^{\mathrm{sur}}-q^{\mathrm{FOM}}|$
    at mid-cycle phase. Top row of each panel: ROM; bottom row: PINN; columns:
    $u$, $v$, $p$, $\omega_z$. The relative $L_2$ error of each panel is
    annotated inset. Errors concentrate in the shear layers and vortex cores;
    the outer potential-flow region is essentially error-free for both
    surrogates.}
  \label{fig:errmaps}
\end{figure}

The pointwise discrepancy of each surrogate against the FOM ground truth is
quantified by the phase-averaged relative $L_2$ error,
\begin{equation}
  \varepsilon_{L_2}(q)
  = \frac{1}{N_\phi}\sum_{k=1}^{N_\phi}
    \frac{\lVert q^{\mathrm{sur}}_k - q^{\mathrm{FOM}}_k \rVert_2}
         {\lVert q^{\mathrm{FOM}}_k \rVert_2},
  \qquad q\in\{u,v,p,\omega_z\},
  \label{eq:relL2}
\end{equation}
evaluated over $N_\phi=24$ phases on the common $288\times144$ wake grid. The
resulting errors are collected in Table~\ref{tab:relL2} for the training
station $\mathrm{Re}=250$, the interpolation Reynolds number $\mathrm{Re}=225$, and
the extrapolation Reynolds number $\mathrm{Re}=255$; their spatial distribution at
mid-cycle phase is mapped in Fig.~\ref{fig:errmaps}.

\begin{table}[htbp]
  \centering
  \caption{Phase-averaged relative $L_2$ field error, Eq.~\eqref{eq:relL2}, of
    the ROM and PINN against the FOM.}
  \label{tab:relL2}
  \begin{tabular}{llcccc}
    \toprule
    Reynolds No. & Surrogate & $\varepsilon_{L_2}(u)$ & $\varepsilon_{L_2}(v)$ & $\varepsilon_{L_2}(p)$ & $\varepsilon_{L_2}(\omega_z)$ \\
    \midrule
    $\mathrm{Re}=250$ (in-sample)& ROM  & 0.0123 & 0.0856 & 0.0396 & 0.0907 \\
      & PINN & 0.0118 & 0.0526 & 0.0504 & 0.1441 \\
    \midrule
    {$\mathrm{Re}=225$ (interpolation)}
      & ROM  & 0.0348 & 0.2037 & 0.1154 & 0.2223 \\
      & PINN & 0.0314 & 0.2172 & 0.1056 & 0.2437 \\
    \midrule
    {$\mathrm{Re}=255$ (extrapolation)}
      & ROM  & 0.0109 & 0.0485 & 0.0536 & 0.0803 \\
      & PINN & 0.0195 & 0.1152 & 0.0673 & 0.1716 \\
    \bottomrule
  \end{tabular}
\end{table}

For all three Reynolds numbers, the streamwise velocity field is well predicted
by both surrogates up to a relative error of $1$--$3.5\%$, showing that the momentum transport structures of the wake are accurately recovered regardless of whether the prediction is done for an in-sample, an interpolated, or an extrapolated data point. At the training and interpolation Re, the PINN model slightly outperforms the ROM on $u$ and significantly on $v$ at $\mathrm{Re}=250$ ($5.3\%$ vs $8.6\%$); the latter is due to the PINN's continuous function space resolving the antisymmetric cross-stream component of the flow more precisely than the truncated modal expansion. Conversely, at the extrapolation Re, the ROM takes the lead on both $u$ and $v$ (the latter with a larger margin of $4.9\%$ vs $11.5\%$), and particularly on $\omega_z$ ($8.0\%$ vs $17.2\%$). This is because the two surrogates use different extrapolation approaches. Due to the affine parametrization in $U_{in}$, the reduced operators are independent of the Reynolds number, so the projection problem is well-posed even right beyond the training range, and only deteriorates due to the Reynolds-independent modal truncation error.

Second, the cross-stream velocity $v$ and the vorticity component $\omega_z$ are the parameters with the largest relative errors at $\mathrm{Re}=225$ ($\sim\!20$--$24\%$ for both surrogates), being more than twice as high as their respective values of the same surrogates at extrapolation stations at $\mathrm{Re}=255$ ($\sim\!5$--$17\%$). In this case, the effect is not related to a modeling issue but to the sensitivity of the metric in Eq.~\eqref{eq:relL2} due to the small magnitude of the spatial norm of $v$ compared to that of $u$. The convergence of two very different models -- entirely data-driven ROM and constrained PINN -- to similar $\varepsilon_{L_2}(v)$ values at each station confirms that the reference scale and phase-sensitivity issues dominate the metric at $\mathrm{Re}=225$, while the difference in the accuracy of the two surrogates becomes apparent at $\mathrm{Re}=255$. The error maps in Fig.~\ref{fig:errmaps}
localize the residual almost entirely to the thin shear layers and vortex
cores while the irrotational outer field is reproduced to machine-relevant
accuracy by both methods at every tested Re.

\subsection{Integral force coefficients}
\label{sec:res-forces}
\begin{figure}[!htbp]
  \centering
  \begin{subfigure}[t]{0.49\linewidth}
    \centering
    \includegraphics[width=\linewidth]{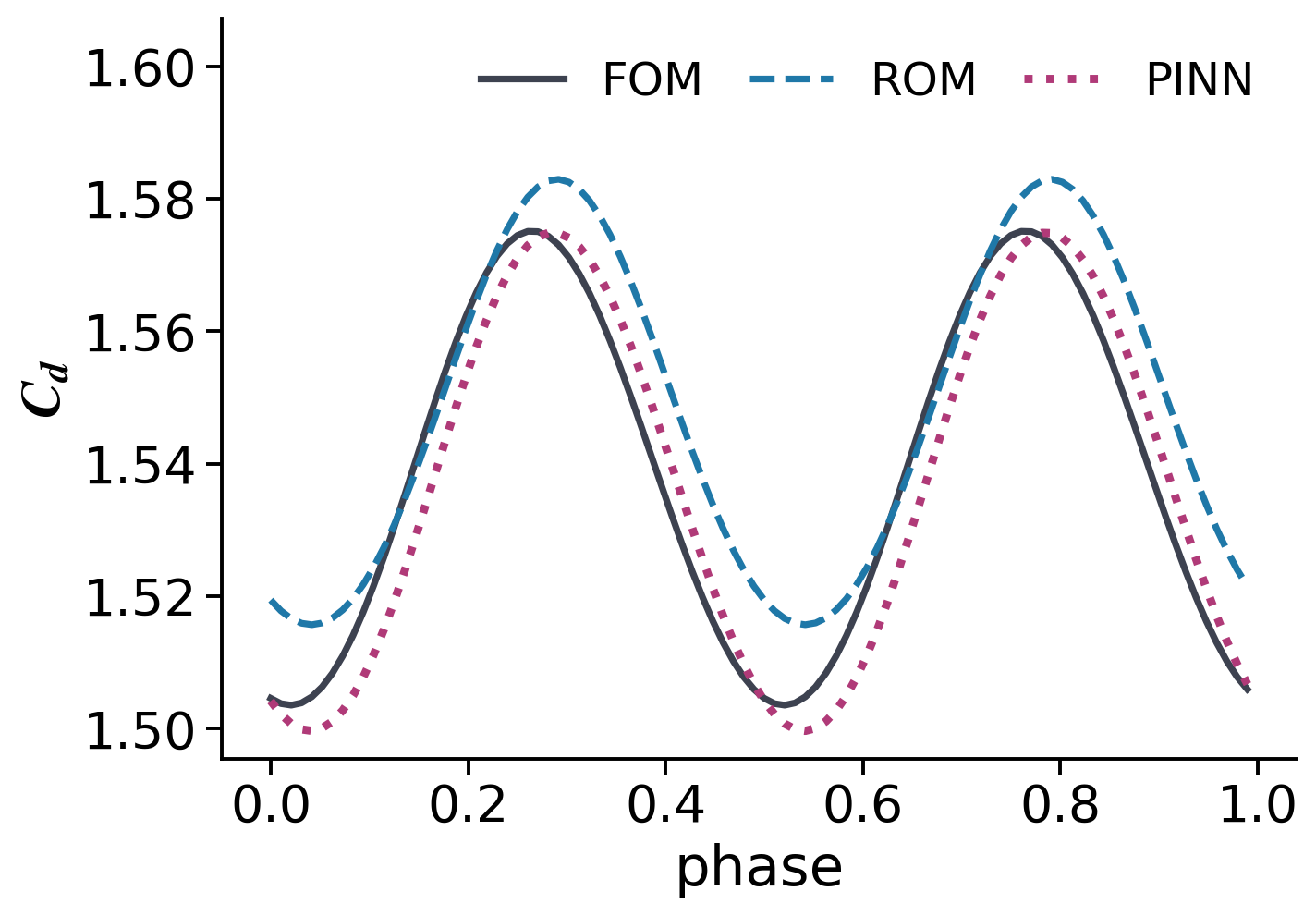}
    \caption{Drag coefficient $C_d$}
    \label{fig:forces_cd}
  \end{subfigure}\hfill
  \begin{subfigure}[t]{0.49\linewidth}
    \centering
    \includegraphics[width=\linewidth]{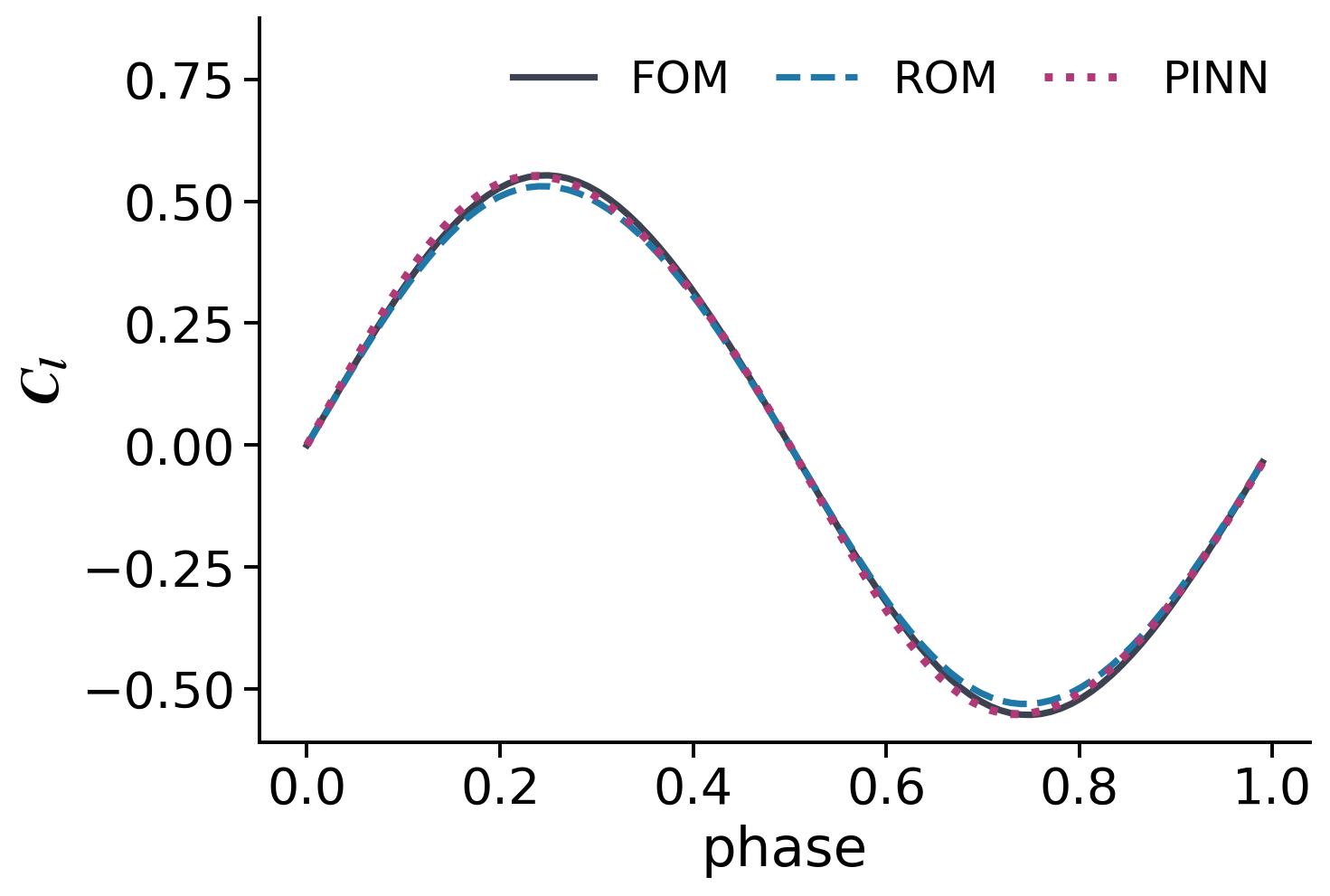}
    \caption{Lift coefficient $C_l$}
    \label{fig:forces_cl}
  \end{subfigure}
  \caption{Phase-resolved (a) drag and (b) lift coefficients at the
    interpolation station $\mathrm{Re}=225$, phase-aligned across the three
    solvers.}
  \label{fig:forces}
\end{figure}

The mean drag coefficient $\overline{C_d}$, lift-oscillation amplitude
$\hat{C_l}$, and Strouhal number are compared against the FOM at three
interpolation stations ($\mathrm{Re}=225,235,245$) and two extrapolation
stations ($\mathrm{Re}=255,260$) in Table~\ref{tab:forces}, with the
phase-resolved $C_d(\phi)$ and $C_l(\phi)$ curves at $\mathrm{Re}=225$ shown
in Fig.~\ref{fig:forces}. PINN forces are obtained from a surface-traction
operator shared across all stations and calibrated once against the FOM
.

\begin{table}[!htbp]
  \centering
  \caption{Integral force coefficients at the interpolation and
    extrapolation test stations. Percentages are relative to the FOM. The percentage in the table shows how much the quantity is off from the reference, i.e., FOM.}
  \label{tab:forces}
  \begin{tabular}{llccc}
    \toprule
    $\mathrm{Re}$ & Method & $\overline{C_d}$ & $\hat{C_l}$ & $\mathrm{St}$ \\
    \midrule
    \multirow{3}{*}{225 (interp.)}
      & FOM  & 1.5388          & 0.5532          & 0.2186 \\
      & ROM  & 1.5282 (0.69\%) & 0.5355 (3.19\%) & 0.2126 \\
      & PINN & 1.4939 (2.92\%) & 0.5623 (1.65\%) & 0.2119 \\
    \midrule
    \multirow{3}{*}{235 (interp.)}
      & FOM  & 1.6582          & 0.6220          & 0.2114 \\
      & ROM  & 1.7251 (4.03\%) & 0.6451 (3.71\%) & 0.2133 \\
      & PINN & 1.6296 (1.73\%) & 0.6370 (2.41\%) & 0.2136 \\
    \midrule
    \multirow{3}{*}{245 (interp.)}
      & FOM  & 1.7808          & 0.6899          & 0.2141 \\
      & ROM  & 1.8520 (4.00\%) & 0.7227 (4.76\%) & 0.2138 \\
      & PINN & 1.7520 (1.62\%) & 0.7065 (2.41\%) & 0.2153 \\
    \midrule
    \multirow{3}{*}{255 (extrap.)}
      & FOM  & 1.9065          & 0.7555          & 0.2116 \\
      & ROM  & 1.9096 (0.16\%) & 0.7374 (2.40\%) & 0.2096 \\
      & PINN & 1.8769 (1.55\%) & 0.7743 (2.48\%) & 0.2170 \\
    \midrule
    \multirow{3}{*}{260 (extrap.)}
      & FOM  & 1.9711          & 0.7949          & 0.2125 \\
      & ROM  & 1.9399 (1.58\%) & 0.7463 (6.12\%) & 0.2079 \\
      & PINN & 1.9423 (1.46\%) & 0.8105 (1.95\%) & 0.2178 \\
    \bottomrule
  \end{tabular}
\end{table}

Both surrogates recover all three integral quantities to within
$\sim\!5\%$ across the full interpolation-to-extrapolation range. The ROM
holds a slight edge on $\overline{C_d}$ near the training band but its
error grows with distance from it (up to $6.1\%$ on $\hat{C_l}$ at
$\mathrm{Re}=260$), consistent with the fixed-basis truncation. The PINN is more consistent across the full range,
recovering $\overline{C_d}$ to within $1.5$--$2.9\%$, $\hat{C_l}$ to within
$1.7$--$2.5\%$, and $\mathrm{St}$ to within $1\%$ at every station tested,
including extrapolation. Unlike the field-level errors of
Sec.~\ref{sec:res-errors}, the integral quantities therefore show no
systematic PINN degradation beyond the training band.

The shedding frequency is encoded parametrically through the fitted Strouhal law
\begin{equation}
  \mathrm{St}(\mathrm{Re}) = 0.1740 + 1.686\times10^{-4}\,\mathrm{Re},
  \label{eq:stfit}
\end{equation}
which yields $\mathrm{St}=0.2119$ at $\mathrm{Re}=225$, in close agreement with
the FOM probe value ($0.2130$) and the ROM estimate ($0.2120$). The linear
$\mathrm{St}(\mathrm{Re})$ trend is consistent with the established
low-Reynolds-number behaviour of the circular-cylinder wake, and its use as a
factored input to the phase-normalized time coordinate is what allows a single
network to span the entire parameter band without frequency smearing.

\subsection{Computational economy and training convergence}
\label{sec:res-cost}
\begin{figure}[!htbp]
  \centering
  \includegraphics[width=0.95\linewidth]{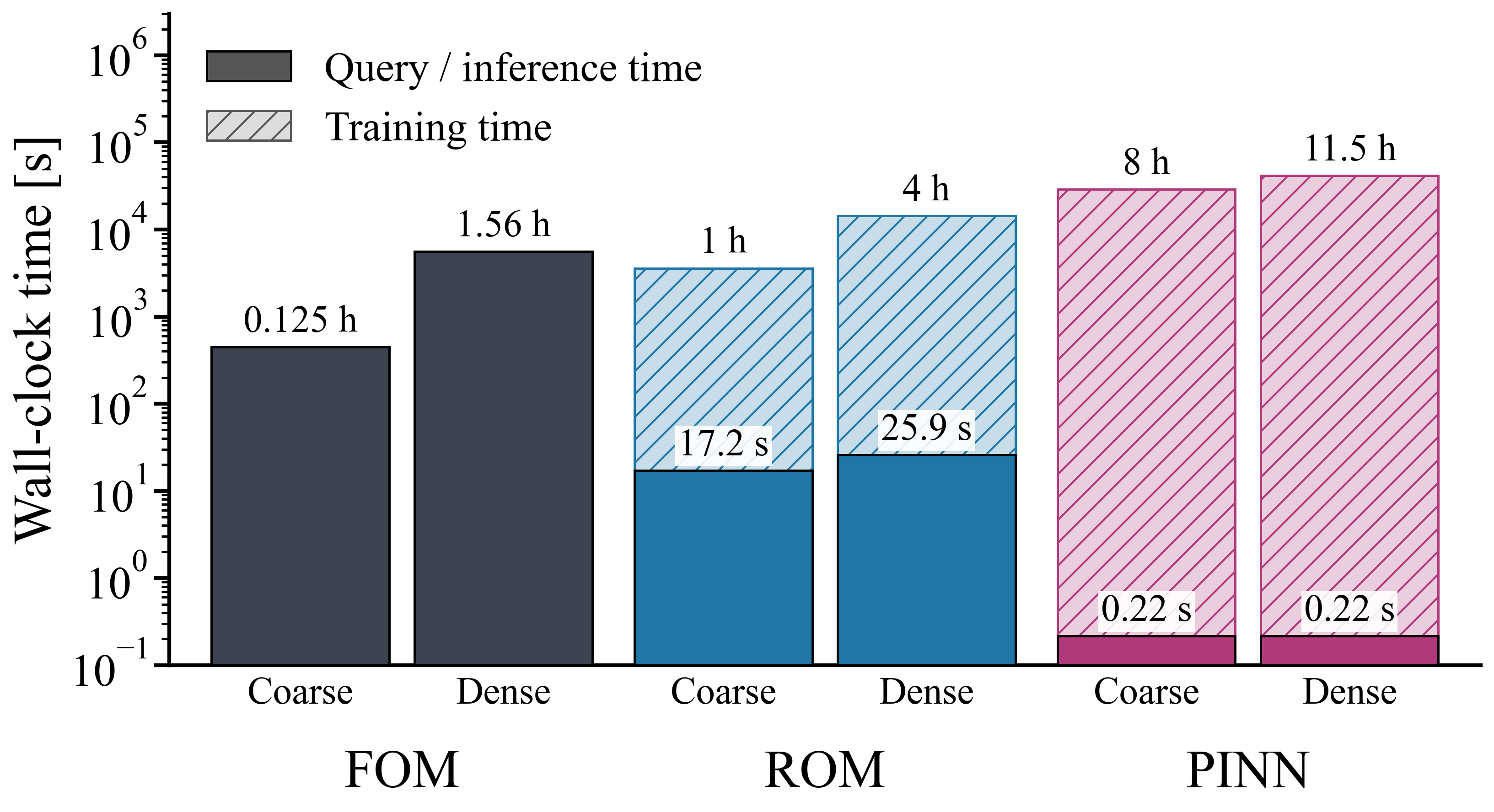}
  \caption{Wall-clock cost of the FOM, ROM, and PINN on the coarse and dense meshes. Solid bars show the time per query for the FOM and ROM and the inference time for the PINN. Hatched bars show the one-time training time of the ROM and PINN.}
  \label{fig:cost}
\end{figure}

The decisive practical advantage of the surrogate models is the reduction of
the online query cost, summarized in Fig.~\ref{fig:cost}. In our case, a single FOM
simulation required \SI{448.3}{\second}; for the ROM, it reduced to \SI{17.2}{\second} (a $26\times$ speed-up) while the PINN model evaluated a
full-period, full-field solution in \SI{0.22}{\second} ($2076\times$ and $80\times$
speedup over the FOM and ROM respectively). These
costs are set by fixed problem dimensions rather than by the queried
Reynolds number, and are essentially unchanged at the extrapolation station
$\mathrm{Re}=255$. This confirms that the surrogate speed-up is preserved
outside the training band. The PINN cost is also paid off once trained; it
incurs no per-Reynolds-number assembly or projection overhead, so it is
independent of the number of parameter queries, whereas the FOM and
ROM pay their full online cost anew at each operating point. The computational cost comparison was also performed for a scale-up model where the mesh cells were increased by $3.7\times$. The results showed that for a scale-up model the FOM simulation time increased from \SI{448}{\second} to \SI{5603}{\second}, while the ROM training and query time increased by $4\times$ and $1.5\times$ respectively. Similarly, the PINNs training time increased by only $1.4\times$ while the inference time remained the same.

We also performed a break-even analysis for the three methods, following the definition in \cite{reich2026parallel}. The break-even point is the smallest number of queries $k^*$ for which the surrogate model becomes cheaper than the FOM:
\begin{equation}
    k^* = \left\lceil \frac{t_{\mathrm{offline}}}{t_{\mathrm{full}} - t_{\mathrm{online}}} \right\rceil ,
\end{equation}
where $t_{\mathrm{offline}}$ is the offline (training) time, $t_{\mathrm{full}}$ is the time required for one FOM solution, and $t_{\mathrm{online}}$ is the time required for one query of the surrogate model. We apply the same expression to the PINN, using its training time as $t_{\mathrm{offline}}$.

\begin{figure}[!htbp]
  \centering
  \begin{subfigure}[t]{0.48\linewidth}
    \centering
    \includegraphics[width=\linewidth]{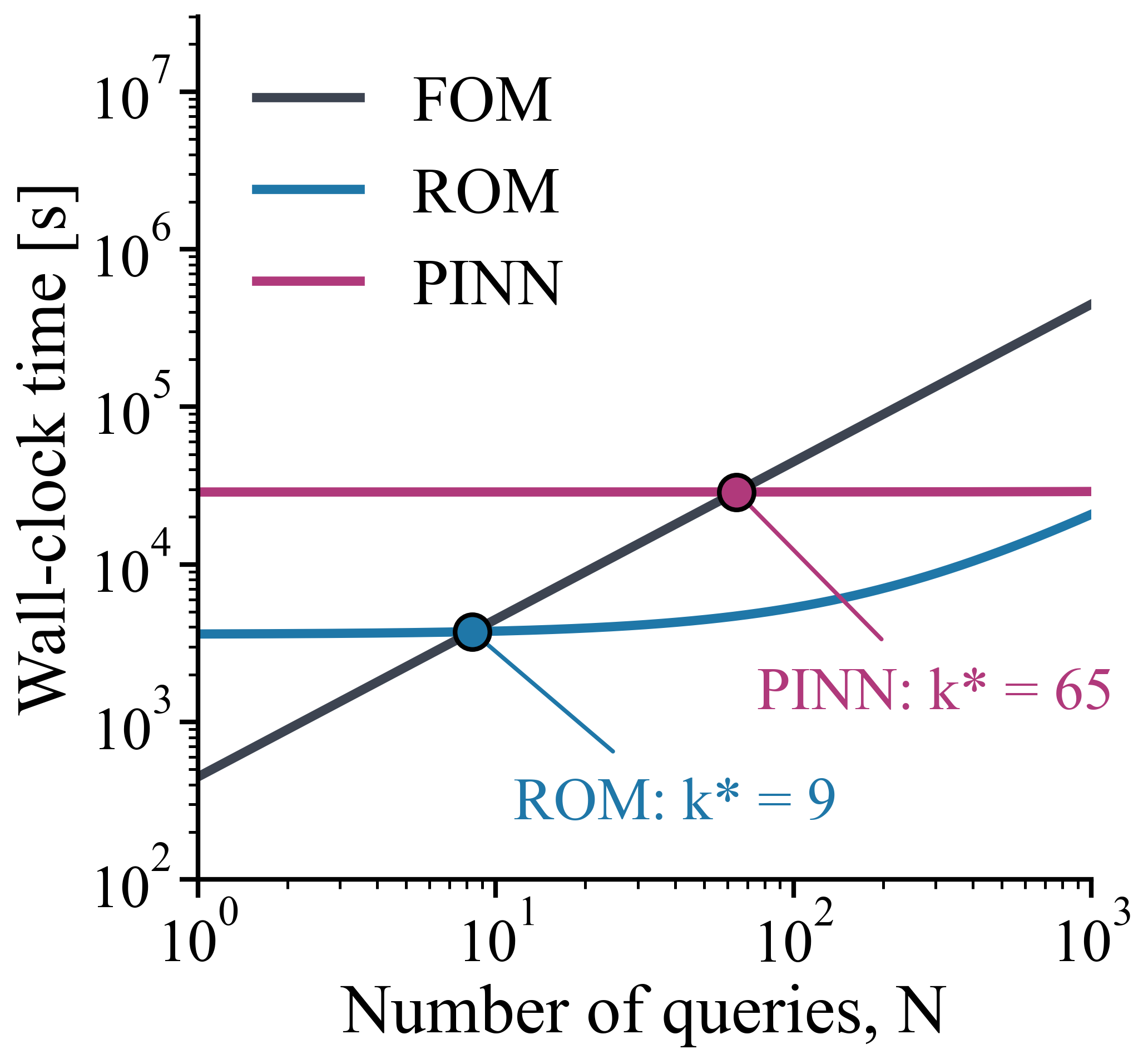}
    \caption{Coarse mesh}
    \label{fig:breakeven_a}
  \end{subfigure}\hfill
  \begin{subfigure}[t]{0.48\linewidth}
    \centering
    \includegraphics[width=\linewidth]{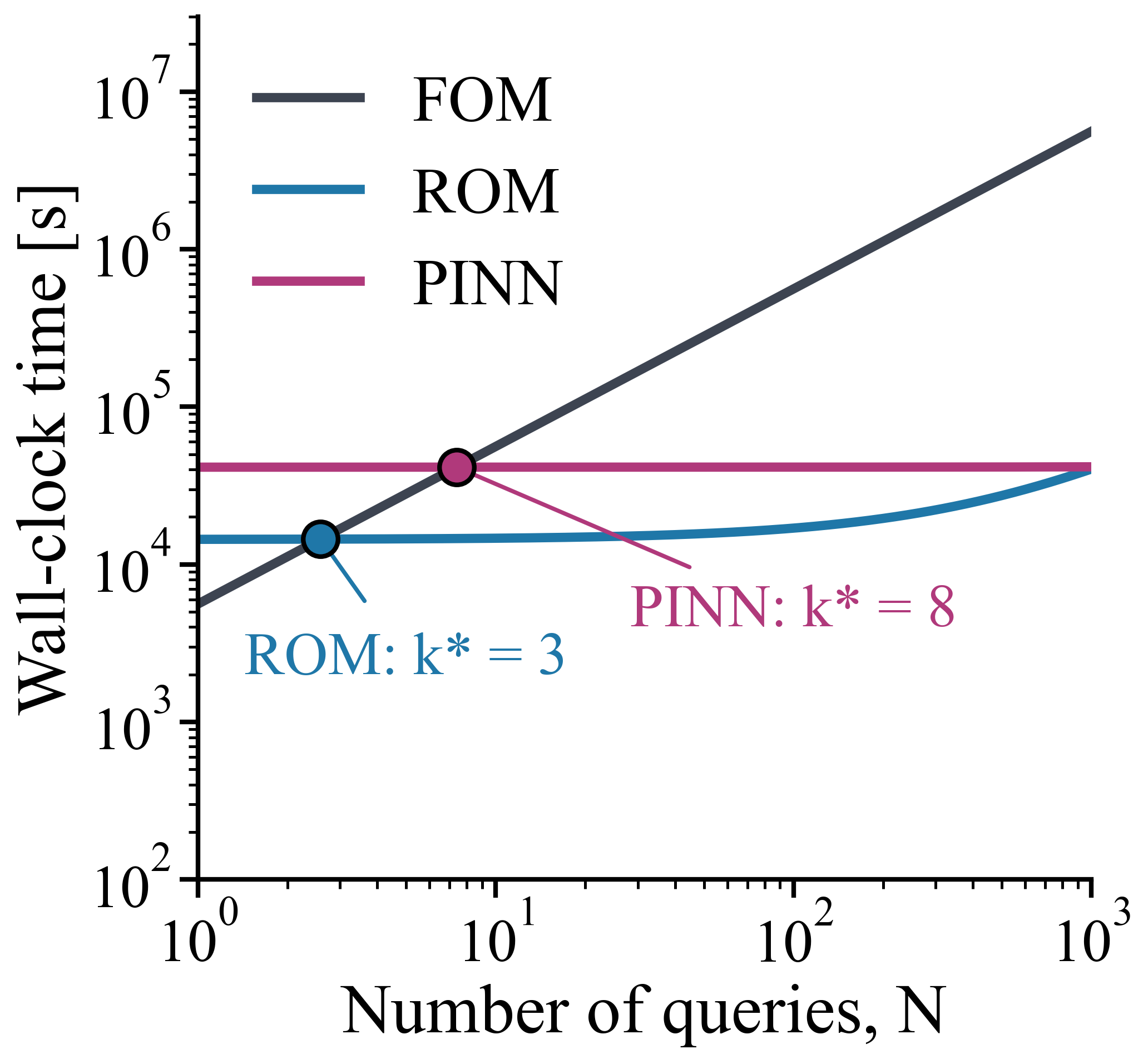}
    \caption{Dense mesh}
    \label{fig:breakeven_b}
  \end{subfigure}
  \caption{Wall-clock time versus number of queries $N$ for the FOM, ROM, and PINN on (a) the coarse mesh and (b) the dense mesh. The markers indicate the break-even point $k^*$ at which each surrogate becomes cheaper than the FOM.}
  \label{fig:breakeven}
\end{figure}

Although the FOM serves as the reference solution but for repeated evaluations, such as for multiple Reynolds numbers, it can be computationally expensive. On the coarse mesh, the break-even point is $k^*=9$ for the ROM and $k^*=65$ for the PINN as shown in Fig. \ref{fig:breakeven}. For the dense mesh, where the mesh size is increased by a factor of $3.7$, the break-even point decreases to $k^*=3$ for the ROM and $k^*=8$ for the PINN. Thus, both surrogates pay off earlier on the denser mesh, with the ROM doing so after fewer queries in both cases. However, for a large number of simulations and a dense mesh, the PINNs can become advantageous due to their short query time. 

\begin{figure}[!htbp]
  \centering
  \includegraphics[width=0.85\linewidth]{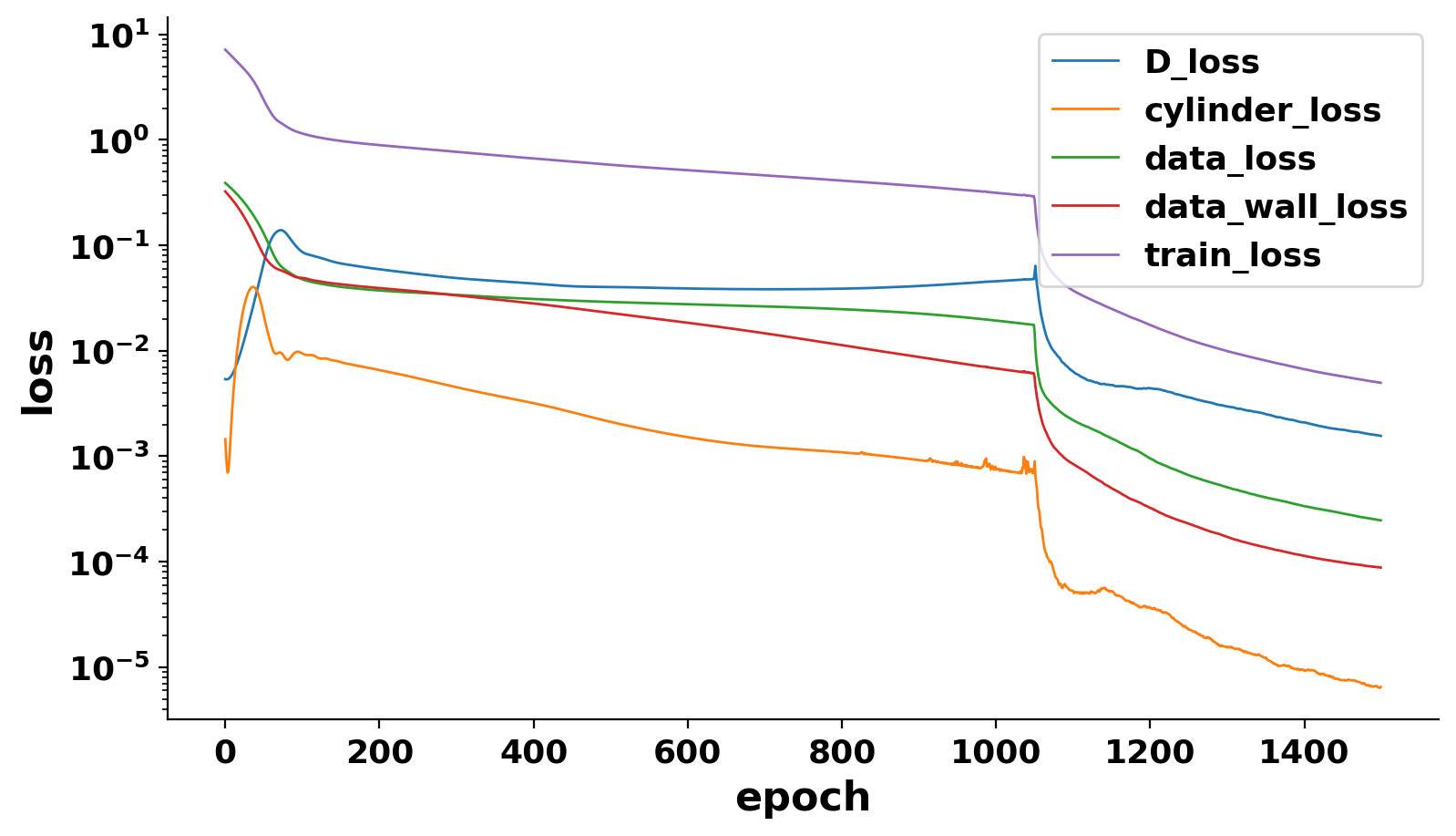}
  \caption{Decomposed PINN training loss versus epoch (logarithmic axis):
    total objective and its data, near-wall data, no-slip, and
    PDE-residual components. The Adam$\rightarrow$L-BFGS switch at
    epoch~1050 produces the sharp terminal decrease of the boundary and data
    terms.}
  \label{fig:loss}
\end{figure}

Training convergence is shown in Fig.~\ref{fig:loss}, we have divided the training loss into data, near-wall, no-slip, and PDE-residual
terms. All terms decrease monotonically, with a pronounced acceleration at
epoch~1050 where the optimizer switches from Adam to L-BFGS; the
second-order finish sharpens the boundary and data terms by one to two
orders of magnitude, essential for the near-wall accuracy underlying the
force estimates. The balanced descent of the physics and data terms
confirms the converged network satisfies the governing equations and the
supervision data concurrently.

\section{Conclusions and future work}
\label{sec:concl}

This work compared a finite-volume FOM, a POD-Galerkin ROM and a hybrid parametric PINN for a two-dimensional vortex shedding past a circular cylinder. Both surrogates were built from the same six FOM solutions over $\mathrm{Re}\in[200,250]$ and assessed against independent FOM simulations at three interpolation ($\mathrm{Re}=225,235,245$) and at two extrapolation Re
($\mathrm{Re}=255,260$) conditions using common geometry, data and metrics. 

The principal quantitative finding is that, within the training interval, both
surrogate models achieve comparable accuracy in flow-field reconstruction and in
the prediction of integral flow quantities, with neither approach demonstrating
uniform superiority across all metrics. The POD--Galerkin reduced-order model
(ROM) provides more robust and reliable flow-field predictions, particularly at
and beyond the boundaries of the training parameter range. In contrast, the
parametric physics-informed neural network (PINN) offers far greater
computational efficiency per query, at the expense of a higher one-time training
cost. Within the training interval, the two surrogates exhibit equivalent
field-level accuracy: phase-averaged relative errors in the streamwise velocity
component range from $1.2\%$ to $3.5\%$ for both models. Moreover, neither
surrogate is consistently more accurate across all field variables
($u$, $v$, $p$ and $\omega_z$). Specifically, the ROM attains higher accuracy
for pressure and vorticity at the in-sample station, whereas the PINN is more
accurate for the cross-stream velocity component. Consequently, within the
sampled parameter space, model selection cannot be justified based on
field accuracy alone.

Beyond the training interval, the ROM is the more robust field predictor, for fundamentally structural reasons. At Re = 255, the ROM is more accurate in all four fields, by approximately a factor of two in cross-stream velocity ($4.9\%$ versus $11.5\%$) and spanwise vorticity ($8.0\%$ versus $17.2\%$). This behaviour is consistent with the ROM construction, i.e., its reduced operators are obtained via Galerkin projection of the discretized Navier–Stokes equations. Because the inlet velocity is incorporated through a lifting function, these operators remain applicable for arbitrary parameter queries. Consequently, at an unseen Reynolds number, the ROM continues to advance dynamics that are consistent with the governing physics, and its error is primarily limited by the extent to which the fixed POD basis represents the out-of-sample solution manifold. The PINN, in contrast, is constrained in the parameter direction mainly by supervision data at six discrete Reynolds numbers. Once the query leaves that support, the soft residual penalty is insufficient to control the solution in the thin shear layers and vortex cores, where the wake changes most rapidly with Reynolds number and where spectral bias is strongest; this is precisely where the PINN error concentrates.

For mean integral loads, the PINN is the more consistent surrogate as it predicts the mean drag within $1.5–2.9\%$ and lift amplitude within $1.7–2.5\% $at all five test Reynolds numbers, with no error growth beyond the training band. ROM errors reach $4.0\% $in mean drag and $6.1\%$ in lift amplitude. The apparent paradox, larger field errors but smaller load errors, is explained by surface integration. Mean forces are dominated by the base-pressure deficit and the separated shear-layer position, which the PINN's data and wall terms anchor directly. Localized errors in the downstream vortex cores, by contrast, contribute little to the surface traction. 

The simulations were performed on an Intel Core i5 (10th generation) CPU and an NVIDIA GTX 1650 GPU. On the coarse mesh, the per-query wall-clock cost was \SI{448.3}{\second} for the FOM, \SI{17.2}{\second} for the ROM, and \SI{0.216}{\second} for the PINN. This corresponds to speed-ups of $26\times$ for ROM and $2076\times$ for the PINN over the FOM. However, the one-time training cost was \SI{1}{\hour} for the ROM and \SI{8}{\hour} for the PINN. The break-even analysis shows that the ROM becomes cheaper than repeated FOM simulation after $k^*=9$ queries and the PINN after $k^*=65$ queries. Increasing the mesh size by $3.7\times$ showed us that the FOM cost rose to \SI{5603}{\second}, whereas the ROM query time increased only to \SI{25.9}{\second} and the PINN inference time remained unchanged. Similarly, the training times increased to \SI{4}{\hour} for ROM and \SI{11.5}{\hour} for the PINN, with the break-even points dropping to $k^*=3$ and $k^*=8$, respectively. Between the two surrogates, the additional PINN training time is repaid by its lower per-query cost only after approximately $1.5\times10^{3}$ queries on the coarse mesh and $1.1\times10^{3}$ queries on the dense mesh. Below these thresholds, the ROM is both the cheaper surrogate and the more accurate field predictor.

These findings translate into explicit guidance for model selection. The FOM remains the essential reference in CFD but is infeasible for many-query applications, and its cost grows rapidly with mesh size. The ROM is the best choice for a limited number of queries, where accurate fields are required, and it is the more trustworthy tool for moderate extrapolation. Its linear basis limits its accuracy for strongly nonlinear features such as the vorticity filaments of the far wake, consistent with the Kolmogorov $n$-width decay. The PINN is best suited to many-query settings, particularly on dense meshes, where its inference cost is independent of mesh size. It predicts integral loads and the shedding frequency with engineering accuracy while reducing the computational cost by several orders of magnitude. In addition, it has $\mathrm{Re}$ as a continuous input and native data assimilation, while its governing equation residual, which ranges from $3.2\times10^{-2}$
at $\mathrm{Re}=225$ to $5.0\times10^{-2}$ at $\mathrm{Re}=265$ is a
truth-free metric of the extrapolation envelope which cannot be delivered
by data-driven ROM.

The current work is bound by some limitations, which lead to multiple future directions. The study is limited to two dimensions, and $\mathrm{Re}\in[200,250]$ below the three-dimensional mode-A instabilities, and thus turbulent regimes and higher Reynolds numbers are out of the present scope; the extrapolation data points only $4\%$ extend past the training interval and cannot be interpreted as prediction capabilities for arbitrary Reynolds number values. The PINN solution depends on the specific architecture, normalization strategy, sampling and loss weightings of the neural network described in this work, and it does not directly yield the shedding frequency but uses a FOM-fitted $\mathrm{St}(\mathrm{Re})$ law. Normalization of the absolute force using the reference area is affected by the uncertainty of the latter in the confined finite volume domain;
hence we rely on the unbiased Strouhal number and on the agreement between surrogate and FOM forces. These limitations map onto a clear road map for future work. Future work must address field and integral accuracy under extrapolation, moving-boundary problems, nonlinear-manifold ROM, reduced-space PINNs, adaptive collocation, and self-adaptive loss weighting. The proposed benchmark protocol provides a consistent basis for these extensions.

\section*{Acknowledgments}
A. M. acknowledges project ROMEU: Reduced Order Models for Environmental and Urban flow (CUP D53D230188800) funded by Ministero Università e Ricerca (MUR), Italy, and the support of Istituto Nazionale di Alta Matematica "Francesco Severi" (INdAM), Gruppo Nazionale per il Calcolo Scientifico (GNCS). A.M and M.P. acknowledge Regional Program FESR Toscana 2021-2027 - Call RS2 2023 "Avanguardia e Qualità nell'Universo del Rowing Acquatico - AQUA ROW" (CUP ST 27717.29122023.043000561\_2634).

\section*{Author Declarations}

\subsection*{Conflict of Interest}
The authors have no conflicts to disclose.

\subsection*{Author Contributions:}
\textbf{Hassaan Idrees:} Conceptualization (equal); Data curation (equal); Methodology (equal); Software (equal); Validation (equal); Visualization (equal); Writing -- original draft (equal). \textbf{Mazhar Shehzad:} Conceptualization (equal); Formal analysis (equal); Methodology (equal); Writing -- original draft (equal). \textbf{Nemo Malhomme:} Conceptualization (equal); Methodology (equal); Software (equal); Validation (equal); Writing -- review \& editing (equal). \textbf{Muhammad Sajid:} Methodology (equal); Project administration (equal); Supervision (equal); Writing -- review \& editing (equal). \textbf{Andrea Mola:} Conceptualization (equal); Methodology (equal); Project administration (equal); Resources (equal);  Supervision (equal); Funding (equal); Writing -- review \& editing (equal). \textbf{Marco Paggi:} Project administration (equal); Resources (equal); Supervision (equal); Funding (equal); Writing -- review \& editing (equal).

\subsection*{Data Availability}
The data that support the findings of this study are available from the corresponding authors upon reasonable request.

\bibliographystyle{elsarticle-num}
\bibliography{references}

\end{document}